\documentclass[11pt]{article}
\usepackage{xcolor}
\usepackage[a4paper,margin=1in]{geometry}
\usepackage{amsmath,amssymb,amsthm,mathtools}
\usepackage{microtype}
\usepackage{enumitem}
\usepackage{booktabs}
\usepackage[hidelinks]{hyperref}
\usepackage[nameinlink,capitalize,noabbrev]{cleveref}
\usepackage[title]{appendix}
\usepackage{float}

\newtheorem{theorem}{Theorem}[section]
\newtheorem{lemma}[theorem]{Lemma}
\newtheorem{corollary}[theorem]{Corollary}
\newtheorem{proposition}[theorem]{Proposition}
\theoremstyle{definition}
\newtheorem{definition}[theorem]{Definition}
\theoremstyle{remark}
\newtheorem{remark}[theorem]{Remark}
\newtheorem{example}[theorem]{Example}
\numberwithin{equation}{section}

\newcommand{\F}{\mathbb F}
\newcommand{\Zn}{\mathbb Z_n}
\newcommand{\Supp}{\operatorname{Supp}}
\newcommand{\rank}{\operatorname{rank}}
\newcommand{\Span}{\operatorname{span}}

\newcommand{\mset}[1]{\{\!\{#1\}\!\}}
\newcommand{\dcaret}[2]{#1\text{\textasciicircum\textasciicircum}#2}

\begin{document}

\title{Wei-type duality for generalized symbol-pair weights of linear codes and its applications}

\author{Xueyan Chen$^1$,~Hongwei Liu$^2$,~Xu Pan$^3$}
\date{\small
$^1$School of Mathematics and Statistics, Central China Normal University, Wuhan, Hubei, 430079, China, xueyanchen@mails.ccnu.edu.cn\\
$^2$School of Mathematics and Statistics, Key Lab NAA-MOE, Central China Normal University, Wuhan, Hubei, 430079, China, hwliu@ccnu.edu.cn\\
$^3$School of Mathematics and Statistics, South-Central Minzu University, Wuhan, Hubei, 430074, China, panxucode@163.com\\
}

\maketitle

\begin{abstract}
In 1991, Wei established a duality theorem showing that the generalized Hamming weight hierarchies of a linear code and its dual code uniquely determine each other. Generalized symbol-pair weights form a natural hierarchy associated with the symbol-pair metric. However, the generalized symbol-pair weight hierarchy of a linear code does not, in general, uniquely determine that of its dual code. In this paper, we first establish a Wei-type duality relation between the generalized symbol-pair weight hierarchies of a linear code and its dual code. This duality relation involves a correction function that can be computed from a generator matrix of the original code. Together with the correction function and the generalized symbol-pair weight hierarchy of the original code completely determine the generalized symbol-pair weight hierarchy of its dual code.
Second, we provide a quotient compression method for linear codes whose parity-check matrices have projectively periodic columns.
Furthermore, we determine the generalized symbol-pair weight hierarchies of their dual codes via the quotient compression method. 
As applications, we derive explicit formulas for the generalized symbol-pair weight hierarchies of simplex codes and Hamming codes whose coordinates are ordered according to a Singer cycle. We also completely determine the generalized symbol-pair weight hierarchies of a family of cyclic codes.
\end{abstract}


\section{Introduction}
Throughout this paper, let $\mathbb{F}_q$ be the finite field of order $q$, where $q=p^e$ and $p$ is a prime. For a positive integer $n$, let $\mathbb{F}_q^{n}$ be the $n$-dimensional vector space over $\mathbb{F}_q$ consisting of all the $n$-tuples $(x_{0},x_{1},\ldots,x_{n-1}),$ where $x_i\in \mathbb{F}_q$ for all $0\leq i\leq n-1.$  All coordinates are indexed by the cyclic group
$\Zn=\{0,1,\ldots,n-1\}$, with indices taken modulo $n$. For a positive number $n$, the set of all integers from $1$ to $n$ is denoted by $[n]$.

\subsection{Generalized Hamming weights of linear codes}
For any vector ${\bf x}=(x_0,x_1,\ldots,x_{n-1})\in\F_q^n$, the Hamming support  of ${\bf x}$ is
$$
 \Supp({\bf x})=\{i\in\Zn~|~x_i\ne 0\},
$$
and the Hamming weight of ${\bf x}$ is $w_H({\bf x})=| \Supp({\bf x})|$. For a subspace $D$ of $\mathbb{F}_q^n$, the Hamming support of $D$ is 
$$
 \Supp(D)=\bigcup_{{\bf c}\in D}\Supp({\bf c}),
$$
and the Hamming weight of $D$ is $w_H(D)=|\Supp(D)|$.

For an $[n,k]_q$-linear code $C$, the $r$-th generalized Hamming weight of $C$ is defined as
$$
d_H^r(C)=\min\{w_H(D)~|~D\leq C,\dim(D)=r\}.
$$
The set $\{d_H^1(C),d_H^2(C),\ldots,d_H^k(C)\}$ is called the generalized Hamming weight hierarchy of $C$.

In 1950, Hamming introduced the concepts of Hamming weight and Hamming distance, which laid the foundation for modern coding theory \cite{Hamming}. The notion of generalized Hamming weights  were introduced  by Helleseth, Kløve, and Mykkeltveit \cite{HKM} in 1977. Ozarow and Wyner, in \cite{OW}, investigated the wiretap channel of type II, in which an eavesdropper can intercept a subset of the transmitted symbols. Their objective was to maximize the eavesdropper's uncertainty about the transmitted information without relying on an encryption key. 
Motivated by this problem, Wei \cite{Wei} employed generalized Hamming weights to characterize the information-theoretic security of linear codes over wiretap channels of type II in 1991.
In particular, he established a duality theorem relating the generalized Hamming weights of a linear code $C$ to those of its dual code $C^\perp$. More precisely,   [Theorem 3, \cite{Wei}] showed that 
$$
\{d_H^r(C)~|~1\leq r\leq k\}\sqcup \{n+1-d_H^s(C^\perp)~|~1\leq s\leq n-k\}
=\{1,2,\ldots,n\},
$$
where $\sqcup$ denotes the disjoint union.
Thus, the generalized Hamming weight hierarchies of  $C$ and $C^\perp$ uniquely determine each other. Since then, considerable research has been devoted to determining and characterizing the generalized Hamming weight hierarchies of certain type linear codes. Such as, Reed-Muller codes \cite{Beelen}, cyclic codes \cite{YLFL}, locally repairable codes \cite{HC} and product codes \cite{WY}, etc. Related properties have also been investigated in \cite{LW,TV,ZLHD}. 
In \cite{XKH},  Xu, Kan and  Han investigated Wei's duality theorem and its various extensions from the perspective of Galois connections, providing a unified framework for Wei-type duality theorems.
\subsection{Generalized symbol-pair weights of linear codes}
For a vector ${\bf x}=(x_0,x_1,\ldots,x_{n-1})\in\F_q^n$, the symbol-pair read vector of ${\bf x}$ is 
$$
 \mathcal P({\bf x})=((x_0,x_1),(x_1,x_2),\ldots,(x_{n-1},x_0)).
$$
The symbol-pair support of ${\bf x}$ is defined as
$$
 \Supp_p({\bf x})=\{i\in\Zn~|~(x_i,x_{i+1})\ne(0,0)\},
$$
and the symbol-pair weight of ${\bf x}$ is $w_p({\bf x})=|\Supp_p({\bf x})|$. For a subspace $D$ of $\mathbb{F}_q^n$, the symbol-pair support of $D$ is 
$$
\Supp_p(D)=\bigcup_{{\bf c}\in D}\Supp_p({\bf c}),
$$
and the symbol-pair weight of $D$ is $w_p(D)=|\Supp_p(D)|$.

In \cite{CB}, motivated by the reading limitations of high-density data storage systems, Cassuto and Blaum introduced the symbol-pair metric in 2011 to address errors arising in symbol-pair read channels, where symbols are read as overlapping pairs. They also provided a relationship between the minimum Hamming distance and the minimum symbol-pair distance of a code. In \cite{CJKWY}, Chee {\it et al.} established a Singleton-type bound for symbol-pair codes and constructed infinite families of MDS symbol-pair codes attaining this bound. After that, many MDS symbol-pair codes have been constructed in \cite{KZL,LELP,QF,TL}. Several new bounds on symbol-pair weights have been established in \cite{CL,ZC}.

Let $C$ be an $[n,k]_q$-linear code. For $1\le r\le k$, the $r$-th generalized symbol-pair weight of $C$ is
$$
d_p^r(C)=\min\{w_p(D)~|~D\le C, ~\dim (D)=r\}.
$$
The set 
$$
 \mathcal{D}_p(C)=\mset{d_p^1(C),d_p^2(C),\ldots,d_p^k(C)}
$$
is called the generalized symbol-pair weight hierarchy of $C$, where $\mset{\cdot}$ denotes the multiset.

To characterize the support structure of higher-dimensional subcodes under the symbol-pair metric, Liu and Pan \cite{LP} introduced generalized symbol-pair weights and investigated their fundamental properties, pair equiweight codes, and linear isomorphisms preserving pair weights. They also explored applications to symbol-pair read wiretap channels of type II.  Subsequently, Liu and Pan \cite{LP1}  extended this concept to generalized $b$-symbol weights, which include  generalized Hamming weights and generalized symbol-pair weights as special cases. They established several bounds and determined generalized weight matrices for simplex codes and certain Hamming codes under specific coordinate orderings. In \cite{LL}, Liang and Liu  studied a Plotkin-type bound for generalized symbol-pair weights and constructed codes attaining this bound.

The generalized symbol-pair weight hierarchy naturally extends the classical generalized Hamming weight hierarchy. However, unlike generalized Hamming weight hierarchies, the generalized symbol-pair weight hierarchies of a linear and its dual code do not uniquely determine each other. The information-theoretic security problem studied under the Hamming metric in \cite{OW} can also be considered in the setting of symbol-pair read channels. Therefore, investigating the relationship between the generalized symbol-pair weight hierarchies of a linear code and its dual code is of considerable theoretical and practical significance.


\subsection{Our contributions of this paper}
In this paper, we provide a  Wei-type relation between the generalized symbol-pair weight hierarchies of a linear code and its dual code. Then, we study a quotient compression method for linear codes whose parity-check matrices have projectively periodic columns and determine the generalized symbol-pair weight hierarchies of their dual codes. Finally, we completely determine the generalized symbol-pair weight hierarchies of three classes of linear codes. These include simplex codes and Hamming codes whose coordinates are ordered according to a Singer cycle, as well as a family of cyclic codes. The main contributions of this paper are summarized as follows.
\begin{itemize}
\item[$\bullet$] In {\bf \cref{main}}, we show a  Wei-type duality relationship between the generalized symbol-pair weight hierarchies of a linear code and its dual code. This relation involves a correction function, which can be computed from a generator matrix of the original code, and the generalized symbol-pair weight hierarchy of that code.
    {\bf Corollary \ref{cor1}} provides a necessary and sufficient condition for the Wei-type duality relation for generalized symbol-pair weights to take the same form as the classical Wei duality.
    
\item[$\bullet$] In {\bf Theorem \ref{thm:qrp}}, we establish a relationship between the generalized inverses of the original cyclic rank profile and its quotient counterpart.  Furthermore, In {\bf Theorem \ref{thm:qgi}}, we determine the generalized symbol-pair weight hierarchies of the corresponding dual codes via the quotient compression method. 
    
\item[$\bullet$] {\bf Theorem \ref{thm:simplex}} determines the generalized symbol-pair weight hierarchies of simplex codes with a Singer-cycle-induced coordinate ordering.  Furthermore, {\bf Theorem \ref{thm:Hamming}} presents the  generalized symbol-pair weight hierarchies of Hamming codes by applying the method given in \cref{main}. In {\bf Theorem \ref{thm:cyclic}}, we provide the generalized symbol-pair weight hierarchies of a family of cyclic codes with the parity-check polynomial $x^d-1$, where $n$ is the length of this cyclic code and $d~|~n$.
\end{itemize}

The rest of the paper is organized as follows. Section $2$ gives some preliminaries and some notations. In Section $3$, we investigate the relationship between the generalized symbol-pair weight hierarchies of a linear code and its dual code. In Section $4$, we provide a quotient-compression method for determining the generalized symbol-pair weight hierarchy of the dual of a linear code with projectively periodic parity-check columns. Section $5$ provides the explicit generalized symbol-pair weight hierarchies of three classes of linear codes.  In section $6$, we draw a conclusion about this article. All computations in this paper were done in MAGMA V2.12-16.

\section{Preliminaries}
This section introduces some notions and basic properties used in this paper. Throughout this paper, we use $\{\cdot\}$ and $\mset{ \cdot }$ to denote sets and multisets, respectively.  We present the following notation for multisets. For nonnegative integers $l_0,l_1,\ldots,l_n$, we write
$$
\mset{\dcaret{0}{l_0},\dcaret{1}{l_1},\ldots,\dcaret{n}{l_n}}
=\mset{\underbrace{0,\ldots,0}_{l_0},
\underbrace{1,\ldots,1}_{l_1},
\ldots,
\underbrace{n,\ldots,n}_{l_n}},
$$
where $\dcaret{i}{l_i}$ indicates that the element $i$ occurs with multiplicity $l_i$. In particular, elements with zero multiplicity are omitted.

For an $[n,k]_q$-linear code $C$, the dual code of $C$ is 
$$
C^{\bot}=\{{\bf x}\in \mathbb{F}_q^n~|~ {\bf x}\cdot{\bf c}=0,\,\forall\,{\bf c} \in C\},$$
where ``$\cdot$'' is the standard Euclidean inner product.
For a vector space $U$ over $\mathbb{F}_q$ with dimension $k$, assume $${\rm SUB}(U)=\{V\,|\, V\text{ is a nonzero subspace of }  U \}$$ 
and
 $${\rm SUB}^{r}(U)=\{V\,|\,V\text{ is a subspace of $U$ with dimension }r\}$$ for $1\leq r\leq k.$
 Then ${\rm SUB}(U)=  \bigcup_{r=1}^{k} {\rm SUB}^{r}(U).$

%

Next, we introduce the cyclic neighborhood operation.
\begin{definition}
For a subset $A\subseteq\Zn$, let $k$ be an integer and let
$$
 A+k=\{i+k\pmod n~|~i\in A\},
$$
then the set  
$$ 
 N(A)=A\cup(A+1)
$$
is called the  {\it cyclic neighborhood} of $A$.
\end{definition}

In this paper, all complements, such as $A^c$, are taken with respect to the ambient cyclic group $\mathbb{Z}_n$.  $[u,v]\pmod n$ denotes the cyclic interval obtained by starting at $u$ and proceeding in increments of $1$ modulo $n$ until $v$ is reached, with both endpoints included.

Let $D$ be a subspace of $ \F_q^n$, if $S=\Supp(D)$, then we have 
$$
\Supp_p(D)=S\cup(S-1).
$$

In the following lemma, we establish the relationship between the symbol-pair support and the Hamming support.

\begin{lemma}\label{lem:containment}
Let $T\subseteq\Zn$ and let $A=T^c$.  For every subspace $D$ of $\F_q^n$, we have 
$$
 \Supp_p(D)\subseteq T
 \quad\Longleftrightarrow\quad
 \Supp(D)\subseteq N(A)^c.
$$
\end{lemma}

\begin{proof}
Let $D\le\F_q^n$ and let $S=\Supp(D)$. Since $\Supp_p(D)=S\cup(S-1)$, we get 
\begin{eqnarray*}
\Supp_p(D)\subseteq T
&\Leftrightarrow&(S\cup(S-1))\cap A=\varnothing\\
&\Leftrightarrow&S\cap A=\varnothing~\text{and}~(S-1)\cap A=\varnothing\\
&\Leftrightarrow&S\cap A=\varnothing~\text{and}~S\cap (A+1)=\varnothing\\
&\Leftrightarrow&S\cap N(A)=\varnothing\\
&\Leftrightarrow&\Supp (D) \subseteq N(A)^c.
\end{eqnarray*}
\end{proof}

Now, we recall the shortening of a linear code and introduce the corresponding shortening dimension.

\begin{definition}\label{sC}
Let $C$ be an $[n,k]_q$-linear code. For any subset $S\subseteq\Zn$, let
$$
C(S^c)=\{\mathbf{c}=(c_0,c_1,\ldots,c_{n-1})\in C~|~
       c_i=0 \text{ for every } i\in S^c\}
 =\{\mathbf{c}\in C~|~\Supp(\mathbf{c})\subseteq S\}.
$$
The code obtained by shortening $C$ on $S^c$ is
$$
C_{S^c}=\{(c_i)_{i\in S}~|~\mathbf{c}\in C(S^c)\}
 \leq\mathbb{F}_q^{|S|},
$$
where the coordinates indexed by $S$ retain their original order. 
The {\it shortening dimension} of $C$ to $S$ is defined by
$$
s_C(S)
=\dim (C_{S^c})
=\dim (C(S^c)).
$$
\end{definition}

In the following lemma, we present the rank-nullity theorem.
\begin{lemma}[\cite{Axler}]\label{null}
If $A$ is an $m \times n$ matrix over a field $\mathbb{F}$, then
$$
n = \operatorname{rank}(A) + \operatorname{nullity}(A),
$$
where  $\operatorname{nullity}(A) =\dim(\ker(A))= \dim(\{{\bf x} \in \mathbb{F}^{n} ~|~A{\bf x}^T = 0\})$.
\end{lemma}

Let $C$ be an $[n,k]_q$-linear code. Let $G=[G_0,G_1,\ldots,G_{n-1}]$ be a generator matrix of $C$ and let $H=[H_0,H_1,\ldots,H_{n-1}]$ be a parity-check matrix of $C$. Then we know that $G$ and $H$ are full-rank matrices. For any subset $S\subseteq \mathbb{Z}_n$, let $G_S$ and $H_S$ denote the submatrices of $G$ and $H$, respectively, consisting of the columns indexed by $S$.

\begin{lemma}\label{scs}
Assume the notation is as given above. Let $C$ be an $[n,k]_q$-linear code. Let $G$ and $H$ be a generator matrix and a parity-check matrix of $C$, respectively. Then we have 
$$
s_C(S)=k-\rank (G_{S^c})
$$
and 
$$
 s_C(S)=|S|-\rank (H_S).
$$
\end{lemma}

\begin{proof}
For any codeword ${\bf c}={\bf y}G \in C$,  where ${\bf y} \in \mathbb{F}_q^k$. We know that
$$\Supp({\bf c})\subseteq S\Longleftrightarrow {\bf y}G_{S^c}={\bf 0},$$
where ${\bf 0}$ is the zero vector.
Let $\varphi:\mathbb{F}_q^k\rightarrow \mathbb{F}_q^{|S^c|}, {\bf y}\mapsto {\bf y}G_{S^c}$.
Thus, we get that 
$$
{\bf c}={\bf y}G  \in C ~\text{with}~\Supp({\bf c})\subseteq S
\Longleftrightarrow  {\bf y}\in \ker(\varphi).
$$
Then we have
$$
s_C(S)=\dim(\ker(\varphi))=k-\dim(Im(\varphi))=k-\rank(G_{S^c}).
$$

By Lemma \ref{null}, we know 
$$
|S|=\rank(H_S)+\dim(\ker(H_S)),
$$
where $\ker(H_S)=\{{\bf x} \in \mathbb{F}^{|S|}~|~H_S{\bf x}^T=0\}$.
Note that $C=\ker(H)=\{{\bf x} \in \mathbb{F}^n ~|~H{\bf x}^T=0\}$ and
$C(S^c)=\{\mathbf{c}=(c_0,c_1,\ldots,c_{n-1})\in C~|~c_i=0 \text{ for every } i\in S^c\}$. Thus, we get that the shortening code of $C$ on $S^c$ is 
$$C_{S^c}=\{{\bf x}=(c_i)_{i\in S}~|~\mathbf{c}\in C(S^c)\}
=\ker(H_S).$$
Then 
$$
\dim(\ker(H_S))=\dim(C_{S^c})=s_C(S).
$$
Therefore, we have 
$$
 s_C(S)=\dim(\ker(H_S))=|S|-\rank (H_S).
$$
\end{proof}


\section{Wei-type duality for generalized symbol-pair weights of linear codes}
In this section, we investigate the relationship between the generalized symbol-pair weight hierarchies of a linear code and its dual code. We begin by recalling some basic notions and notation related to the generalized symbol-pair weights of linear codes.

\begin{definition}\label{def41}
Let $C$ be an $[n,k]_q$-linear code, for an integer $1\leq a\leq n$, the {\it multiplicity function} is defined by
$$
\mu_C(a)=|\{r\in [k]~|~d_p^r(C)=a\}|.
$$
For integer $0\leq b\leq n$, the {\it cumulative counting function} is defined by
$$
P_C(b)=|\{r\in [k]~|~d_p^r(C)\leq b\}|=\sum_{a=1}^{b}\mu_C(a).
$$
In particular, we have
$$
P_C(0)=0,~P_C(n)=k~\text{and}~\mu_C(a)=P_C(a)-P_C(a-1)
$$
for all $1\leq a \leq n$
\end{definition}

In the following lemma, we present a property for the cumulative counting function $P_C$.
\begin{lemma}\label{PCa}
Let $C$ be an $[n,k]_q$-linear code, for an integer $0\leq a \leq n$, we have 
$$
P_C(a)=\max\{\dim(D)~|~D \le C, w_p(D)\leq a\}
$$
and 
$$
d_p^r(C)=\min\{a\in \Zn~|~ P_C(a)\geq r\}.
$$
\end{lemma}

\begin{proof}
For any subspace $D_1\le D_2\le \mathbb{F}_q^n$, we have $\Supp_p(D_1)\subseteq \Supp_p(D_2)$. Hence, we get 
$$w_p(D_1)=|\Supp_p(D_1)|\leq |\Supp_p(D_2)|=w_p(D_2).$$
For any integer $1\leq r \leq k-1$, let $D \in {\rm SUB}^{r+1}(C)$ with $d_p^{r+1}(C)=w_p(D)$ and let $D_0 \in {\rm SUB}^{r}(D)$. Then we have 
$$d_p^r(C)\leq w_p(D_0)\leq w_p(D)=d_p^{r+1}(C).$$

Fix an integer $0\leq a \leq n$, let 
$$
\theta=\max\{\dim(D)~|~D \le C, w_p(D)\leq a\}.
$$
Since ${\bf 0} \le C$ and $w_p({\bf 0})=0\leq a$ for all $0\leq a \leq n$, then we know that $\{\dim(D)~|~D \le C, w_p(D)\leq a\}$ is nonempty. Note that 
$$
\{\dim(D)~|~D \le C, w_p(D)\leq a\}\subseteq\{\dim(D)~|~D \le C \}\subseteq\{0,1,2,\ldots,k\}.
$$
Then we know that $\theta$ is well-defined. Suppose $\theta=0$, by the definition, we have $a=0$. Thus, we obtain  $\theta=0=P_C(a)$. Next, we assume that $\theta\geq 1$.
Let $D^*\le C$ such that 
$$
 \theta=\dim(D^*)~\text{and}~w_p(D^*)\leq a.
$$
Let $\{v_1,v_2,\ldots,v_{\theta}\}$ be a basis of $D^*$. For any $1\leq r\leq \theta $, let
$$
D_r=\operatorname{span}_{\mathbb F_q}\{v_1,v_2,\ldots,v_r\}.
$$
Then we have
$$
D_r\le D^*\le C ~\text{and}~\dim(D_r)=r.
$$
Thus,
$$
d_p^r(C)\leq w_p(D_r)\leq w_p(D^*)\leq a.
$$
Therefore, we get 
$$
\{1,2,\ldots,\theta\} \subseteq \{r\in [k]~|~d_p^r(C)\leq a\}.
$$
Next, we prove that 
$$\{r\in [k]~|~d_p^r(C)\leq a\}\subseteq\{1,2,\ldots,\theta\}.$$
Indeed, suppose there is a $r>\theta$ such that $ d_p^r(C)\leq a$, then there exists a $D\in {\rm SUB}^r(C)$ such that $w_p(D)\leq a$. Thus, we get that
$$
\dim(D)=r>\theta,
$$
which contradicts the definition of $\theta$.  Hence, 
$$\{r\in [k]~|~d_p^r(C)\leq a\}\subseteq\{1,2,\ldots,\theta\}.$$
Therefore, we obtain
$$
\{r\in [k]~|~d_p^r(C)\leq a\}=\{1,2,\ldots,\theta\}.
$$
Then we have $P_C(a)=|\{r\in [k]~|~d_p^r(C)\leq a\}|=\theta$, i.e.,
$$
P_C(a)=\max\{\dim(D)~|~D \le C, w_p(D)\leq a\}.
$$
For any $1\leq r \leq k$,  we get 
$$
d_p^r(C)\leq a \Longleftrightarrow r \in \{1,2,\ldots,\theta\}\Longleftrightarrow r\leq \theta.
$$
Note that $P_C(a)=\theta$, then we have  
$$
d_p^r(C)\leq a\Longleftrightarrow r\leq P_C(a).
$$

Fix a $1\leq r \leq k$, we know 
$$
\{a\in \Zn~|~ P_C(a)\geq r\}
=\{a\in \Zn~|~ d_p^r(C)\leq a\}
=\{d_p^r(C),d_p^r(C)+1,\ldots,n\}.
$$
Then we obtain 
$$
\min\{a\in \Zn~|~ P_C(a)\geq r\}=\min\{d_p^r(C),d_p^r(C)+1,\ldots,n\}=d_p^r(C).
$$
\end{proof}

Next we define the cyclic rank profile and a correction function for a linear code.
\begin{definition}\label{def:cyclic-rank}
Let $C$ be an $[n,k]_q$-linear code and let $G$ be a  generator matrix of $C$. For each subset $A\subseteq\Zn$, let
$$
\nu_C(A)=|N(A)|-s_C(N(A))=|N(A)|-k+\rank (G_{N(A)^c}).
$$
$\nu_C(A)$ is called the {\it neighborhood rank} of $A$  with respect to $C$.
Note that, the rank of an empty column submatrix is defined to be zero. In particular, $\nu_C(\varnothing)=0$ and $\nu_C(\mathbb{Z}_n)=n-k$.
The {\it cyclic rank profile} of  $C$ is defined as follows:
\begin{eqnarray*}
 F_C:\{0,1,\ldots,n\}&\longrightarrow&\{0,1,\ldots,n-k\}\\
 a&\mapsto& \min_{\substack{A\subseteq\Zn\\|A|=a}}\nu_C(A).
\end{eqnarray*}
In particular,  $F_C(0)=0$ and $F_C(n)=n-k$.
\end{definition}

\begin{remark}\label{remark1}
The value of $\nu_C(A)$ is independent of the choice of generator matrix.
\end{remark}

\begin{proof}
Let $C$ be an $[n,k]_q$-linear code and let $G,\tilde{G}$ are two different generator matrices of $C$. Then we know that there exists a invertible matrix $M$ such that $\tilde{G}=MG$. For any subset $S\subseteq \Zn$, we have 
$$
\tilde{G}_{S}=MG_{S}.
$$
Since $M$ is invertible, then we get 
$$
\rank(\tilde{G}_{S})=\rank(MG_{S})=\rank(G_{S}).
$$
Hence, for any subset $A\subseteq \mathbb{Z}_n$, we know that 
$\rank(\tilde{G}_{N(A)^c})=\rank(G_{(A)^c}).$
Hence, the value of $\nu_C(A)$ is independent of the choice of generator matrix.
\end{proof}

\begin{definition}\label{def:correction}
Assume the natation is as given above. Let $C$ be an $[n,k]_q$-linear code, for an integer $0\leq a \leq n$, the {\it correction function} of $C$ is define by
$$
\delta_C(a)=a-F_C(a)-P_C(a).
$$
In particular, we have $\delta_C(0)=0$ and $\delta_C(n)=0$.
\end{definition}

In the following lemma, we provide a relation between cyclic rank profile  of a linear code and the cumulative counting function of its dual code.

\begin{lemma}\label{mu1}
Let $C$ be an $[n,k]_q$-linear code with a generator matrix $G$ and let $C^\perp$ be the dual code of $C$. For any integer $0\leq a \leq n$, we have 
$$
P_{C^\perp}(n-a)=n-k-F_C(a).
$$
Consequently, for any integer $1\leq a \leq n$, we  obtain
$$
\mu_{C^\perp}(n+1-a)=F_C(a)-F_C(a-1).
$$
\end{lemma}

\begin{proof}
Fix a subset $A\subseteq \Zn$ and let
$$
V_A=\{{\bf x}=(x_0,x_1,\ldots,x_{n-1})\in \mathbb{F}_q^n~|~G{\bf x}^T={\bf 0},x_j=0 ~\text{for every}~ j \in N(A)\},
$$
where $\mathbf{0}$ denotes the zero vector.
Note that $G{\bf x}^T={\bf 0}$ if and only if ${\bf x} \in C^\perp$. Hence, for any subcode $D$ of $ C^\perp$, by \cref{lem:containment}, we have
\begin{equation}\label{eq:00}
\Supp_p(D)\subseteq A^c
\Longleftrightarrow \Supp(D)\subseteq N(A)^c
\Longleftrightarrow D\in {\rm SUB}(V_A).
\end{equation}
Thus $V_A$ is the largest subcode of $C^\perp$ whose pair support
is contained in $A^c$.

Let $S=N(A)^c$. For each vector ${\bf x}=(x_0,x_1,\ldots,x_{n-1}) \in V_A$, we know that $G{\bf x}^T={\bf 0}$ and $x_j=0$ for all $j \in S^c$,
then we get  $G_S{\bf x}_S^T={\bf 0}.$ Thus, we know  ${\bf x}_S \in \ker(G_S)$.
Conversely, for each vector ${\bf y} \in \ker(G_S)$, then ${\bf y}$ can be extends by zero on $S^c$ to a vector of $V_A$. This yields a natural linear isomorphism between $V_A$ and $\ker (G_S)$. By Lemma \ref{null}, we know 
$$
\begin{aligned}
 \dim (V_A)
 &=\dim( \ker(G_S))\\
 &=|S|-\rank (G_S)\\
 &=|N(A)^c|-\rank (G_{N(A)^c})\\
 &=n-|N(A)|-\rank (G_{N(A)^c})\\
 &=n-k-\bigl(|N(A)|-k+\rank (G_{N(A)^c})\bigr)\\
 &=n-k-\nu_C(A).
 \end{aligned}
$$

For any subset $A\subseteq \Zn$ with  $|A|=a$. Suppose $\Supp_p(V_A)\subseteq A^c$, then  we have  $w_p(V_A)=|\Supp_p(V_A)|\leq n-a$. Note that 
$P_{C^\perp}(n-a)=\max\{\dim(D)~|~D \le C^\perp, w_p(D)\leq n-a\}$, then we get 
$$
\dim(V_A)\leq P_{C^\perp}(n-a).
$$
Suppose $w_p(D)\leq n-a$ for some subcode $D$ of $C^\perp$. Let $T=\mathbb{Z}_n\setminus \Supp_p(D)$, then $|T|\geq a$. Let $A$ be an $a$-subset of $T$, then we have  $A\cap \Supp_p(D)=\varnothing$.
Hence $\Supp_p(D)\subseteq A^c$. By Equation \eqref{eq:00}, we know that
$$
D\in {\rm SUB}(V_A) ~\text{and}~\dim(D) \leq \dim(V_A).
$$
Hence, we have 
$$
\begin{aligned}
P_{C^\perp}(n-a)
=\max_{\substack{A\subseteq\Zn\\|A|=a}}\dim(V_A)
=\max_{\substack{A\subseteq\Zn\\|A|=a}} \bigl(n-k-\nu_C(A) \bigr)
=n-k-\min_{\substack{A\subseteq\Zn\\|A|=a}}\nu_C(A)
=n-k-F_C(a).
\end{aligned}
$$

By Definition \ref{def41}, we know 
$$ 
\begin{aligned}
\mu_{C^\perp}(n+1-a)
&=P_{C^\perp}(n+1-a)-P_{C^\perp}(n-a)\\
&=n-k-F_C(a-1)-[n-k-F_C(a)]\\
&=F_C(a)-F_C(a-1)
\end{aligned}
$$
for all $1\leq a \leq n$.
\end{proof}

In the following theorem, we establish a relationship between the generalized symbol-pair weight hierarchies of a linear code and its dual code.

\begin{theorem}\label{main}
Let $C$ be an $[n,k]_a$-linear code and let $C^\perp$ be the dual code of $C$. For any integer $1\leq a \leq n$, we have 
\begin{equation}\label{eq:main}
\mu_{C^\perp}(n+1-a)=1-\mu_C(a)+\delta_C(a-1)-\delta_C(a).
\end{equation}
Thus, the generalized symbol-pair weight hierarchy of $C^\perp$ is completely determined by $ \mathcal{D}_p(C)$ and $\delta_C$. In particular, If $\mset{\mu_{C^\perp}(a)~|~1\leq a\leq n}=\mset{l_1,l_2\ldots,l_n}$, then we have
$$
\mathcal{D}_p(C^\perp)=
\mset{\dcaret{1}{l_1},\dcaret{2}{l_2},\ldots,
\dcaret{n}{l_n}}.
$$
\end{theorem}

\begin{proof}
For any integer $1\leq a \leq n$, by Definition \ref{def:correction}, we know that 
\begin{equation*}
\delta_C(a)=a-F_C(a)-P_C(a)
\end{equation*}
and
\begin{equation*}
\delta_C(a-1)=a-1-F_C(a-1)-P_C(a-1).
\end{equation*}
Hence, we get 
$$
\delta_C(a)-\delta_C(a-1)=1-(F_C(a)-F_C(a-1))-(P_C(a)-P_C(a-1)).
$$
By \cref{mu1} and Definition \ref{def41}, we know that $F_C(a)-F_C(a-1)=\mu_{C^\perp}(n+1-a)$ and $P_C(a)-P_C(a-1)=\mu_C(a)$. Thus,
$$
\delta_C(a)-\delta_C(a-1)=1-\mu_{C^\perp}(n+1-a)-\mu_C(a),
$$
then we obtain 
$$
\mu_{C^\perp}(n+1-a)=1-\mu_C(a)-\delta_C(a)+\delta_C(a-1).
$$

Since $1\leq a \leq n$,  we have $1\leq n+1-a\leq n$. If 
$\mset{\mu_{C^\perp}(1),\mu_{C^\perp}(2),\ldots,\mu_{C^\perp}(n)}
=\mset{l_1,l_2,\ldots,l_n},$ by Definition \ref{def41}, then we know 
$$
\mathcal{D}_p(C^\perp)=\mset{\dcaret{1}{l_1},\dcaret{2}{l_2},\ldots,
\dcaret{n}{l_n}}.
$$
\end{proof}

The following example illustrates \cref{main}.
\begin{example}
Let $C$ be a $[6,2,4]_2$-linear code with a generator matrix
$$
G=\left(\begin{array}{ccccc c}
1& 1& 0& 0& 1& 1\\
0& 0& 1& 1& 1& 1\\
\end{array}
\right).
$$

Using Magma, we have 
$$
\mathcal{D}_p(C)=\mset{d_p^r(C)~|~1\leq r\leq 2}=\mset{5,6}
$$
and 
$$
\mset{F_C(a)~|~0\leq a\leq 6} =\mset{0, 2, 3, 3, 4, 4, 4}. 
$$
Then we get 
$$
\mset{\delta_C(a)~|~0\leq a \leq 6}=\mset{0,-1,-1,0,0,0,0}.
$$
Thus, by \cref{main}, we obtain 
$$
\begin{array}{c}
\mu_{C^\perp}(6)=1-\mu_C(1)-\delta_C(1)+\delta(0)=1-0+1+0=2,\\
\mu_{C^\perp}(5)=1-\mu_C(2)-\delta_C(2)+\delta(1)=1-0+1-1=1,\\
\mu_{C^\perp}(4)=1-\mu_C(3)-\delta_C(3)+\delta(2)=1-0-0-1=0,\\
\mu_{C^\perp}(3)=1-\mu_C(4)-\delta_C(4)+\delta(3)=1-0-0+0=1,\\
\mu_{C^\perp}(2)=1-\mu_C(5)-\delta_C(5)+\delta(4)=1-1-0+0=0,\\
\mu_{C^\perp}(1)=1-\mu_C(6)-\delta_C(6)+\delta(5)=1-1-0+0=0.\\
\end{array}
$$
Hence, we get  
$\mset{\mu_{C^\perp}(a)~|~1\leq a\leq 6}=\mset{0,0,1,0,1,2}.$
Therefore, we obtain
$$
\mathcal{D}_p(C^\perp)=\mset{d_p^r(C^{\bot})~|~ 1\leq r\leq 4}=\mset{\dcaret{1}{0},\dcaret{2}{0},\dcaret{3}{1},
\dcaret{4}{0},\dcaret{5}{1},\dcaret{6}{2}}=\mset{3,5,6,6},
$$
which is also checked by Magma.
\end{example}

\begin{remark}\label{remark:dual}
\cref{main} shows that the generalized symbol-pair weight hierarchy of the dual code can be determined from the generalized pair weight hierarchy of the original code together with a correction function. However, in general, the generalized symbol-pair weight hierarchy of the dual code cannot be determined solely from the generalized symbol-pair weight hierarchy of the original code. 
\end{remark}

The following example illustrates \cref{remark:dual}. We provide two linear codes with identical generalized symbol-pair weight hierarchies but different correction functions and dual weight hierarchies.

\begin{example}
Let $C_1$ be an $[8,4,2]_2$-linear code with a generator matrix
$$
G_1=\left(\begin{array}{ccccc ccc}
1& 0
& 0& 0& 1& 0& 0& 1\\
0& 1& 0& 0& 1& 1& 0& 1\\
0& 0& 1& 0& 0& 0& 1& 0\\
0& 0& 0& 1& 0& 0& 1& 1\\
\end{array}
\right),
$$ 
and let $C_2$ be an $[8,4,2]_2$-linear code generated by
$$
G_2=\left(\begin{array}{ccccc ccc}
1& 0& 1& 0& 0& 1& 1& 1\\
0& 1& 0& 0& 0& 1& 0& 1\\
0& 0& 0& 1& 0& 0& 0& 1\\
0& 0& 0& 0& 1& 1& 1& 1
\end{array}
\right).
$$
Using Magma, we have $\mathcal{D}_p(C_1)=\mathcal{D}_p(C_2)=\mset{4,6,8,8}$.  

By \cref{def:cyclic-rank} and \cref{def:correction}, we obtain 
$$
\mset{F_{C_1}(a)~|~0\leq a \leq 8}=\mset{0, 2, 2, 3, 3, 4, 4, 4, 4}
$$
and 
$$
\mset{\delta_{C_1}(a)~|~0\leq a \leq 8}=\mset{0,-1,0,0,0,0,0,1,0}.
$$
By \cref{main}, we get
$$
\mset{\mu_{C_1^\perp}(a)~|~1\leq a \leq 8}=\mset{0,0,0,1,0,1,0,2}.
$$
Hence, we obtain $\mathcal{D}_p(C_1^{\bot})=\mset{4,6,8,8}$, which is also checked by Magma.

By \cref{def:cyclic-rank} and \cref{def:correction}, we get 
$$
\mset{F_{C_2}(a)~|~0\leq a \leq 8}=\mset{0, 2, 3, 3, 3, 4, 4, 4, 4 }
$$
and
$$
\mset{\delta_{C_2}(a)~|~0\leq a \leq 8}=\mset{0,-1,-1,0,0,0,0,1,0}.
$$
By \cref{main}, we have 
$$
\mset{\mu_{C_2^\perp}(a)~|~1\leq a \leq 8}=\mset{0,0,0,1,0,0,1,2}.
$$
Hence, we obtain
$\mathcal{D}_p(C_2^{\bot})=\mset{4,7,8,8}$, which is also verified by Magma.
\end{example}

\begin{corollary}\label{cor1}
Assume the notation is as given above. Let $C$ be an $[n,k]_q$-linear code and let $C^\perp$ be the dual code of $C$.  The following conditions are equivalent:
\begin{description}
\item [(a)] $\delta_C(a)=0$ for every $0\leq a \leq n$.

\item [(b)] For every $0\leq a \leq n$, $P_{C^\perp}(a)=P_{C}(n-a)+a-k$.

\item [(c)] For every $1\leq a \leq n$, $\mu_C(a)+\mu_{C^\perp}(n+1-a)=1$.

\item [(d)] 
$
\{d_p^r(C)~|~1\leq r \leq k\} \sqcup \{n+1-d_p^s(C^\perp)~|~1\leq s \leq n-k\}=\{1,2,\ldots,n\},
$ where $\sqcup$  denotes the disjoint union.
\end{description}
\end{corollary}

\begin{proof}
${\bf (a)}\Leftrightarrow {\bf (b)}$. Since $\delta_C(a)=a-F_C(a)-P_C(a)$ for any $0\leq a \leq n$,  we get
$$
F_C(a)=a-P_C(a)-\delta_C(a).
$$
By  \cref{mu1}, we know $P_{C^\perp}(n-a)=n-k-F_C(a)$. Hence, we have 
$$
P_{C^\perp}(n-a)=P_C(a)+\delta_C(a)+n-k-a.
$$
Therefore, we obtain 
$$
P_{C^\perp}(a)=P_C(n-a)+\delta_C(n-a)+n-k-(n-a)=P_C(n-a)+\delta_C(n-a)+a-k.
$$
Then we have that $\delta_C(a)=0$ for every $0\leq a \leq n$ if and only if $P_{C^\perp}(a)=P_{C}(n-a)+a-k$ for every $0\leq a \leq n$.

${\bf (a)}\Rightarrow {\bf (c)}$. Suppose  $\delta_C(a)=0$ for every $0\leq a \leq n$, by \cref{main}, we have 
$$
\mu_{C^\perp}(n+1-a)=1-\mu_C(a)+\delta_C(a-1)-\delta_C(a)
$$
for every $1\leq a \leq n$.
Hence, $\mu_{C^\perp}(n+1-a)=1-\mu_C(a)$ for any $1\leq a \leq n$, i.e., $\mu_C(a)+\mu_{C^\perp}(n+1-a)=1$ for any $1\leq a \leq n$.

${\bf (c)}\Rightarrow {\bf (a)}$. Suppose $\mu_C(a)+\mu_{C^\perp}(n+1-a)=1$ for every $1\leq a \leq n$, by \cref{main}, we get $\delta_C(a-1)=\delta_C(a)$ for all $1\leq a\leq n$. Note that $\delta_C(0)=0$, then we know that $\delta_C(a)=0$ for all  $0\leq a\leq n$.

Let $m=n-k$ and let
$$
A=\{d_p^r(C)~|~1\leq r \leq k\},\quad B=\{n+1-d_p^s(C^\perp)~|~1\leq s\leq m\}.
$$

${\bf (c)}\Rightarrow {\bf (d)}$. Suppose $\mu_C(a)+\mu_{C^\perp}(n+1-a)=1$ for every $1\leq a \leq n$. Note that both
$$
\mu_{C^\perp}(n+1-a)
=|\{s\in [m]~|~d_p^s(C^\perp)=n+1-a\}|
=|\{s\in [m]~|~n+1-d_p^s(C^\perp)=a\}|
$$
and $\mu_C(a)$ are nonnegative integers.  
Since $\mu_C(a)+\mu_{C^\perp}(n+1-a)=1$ for every $1\leq a \leq n$, we have that for any $1\leq a \leq n$, 
$$a \in A ~\text{and}~ a \notin B$$
or 
$$a \in B~\text{and} ~a \notin A.$$
Thus, we know  $A\bigcap B=\varnothing$ and $A\bigcup B=\{1,2,\ldots,n\}$.

${\bf (d)}\Rightarrow {\bf (c)}$. Suppose $A\bigsqcup B=\{1,2,\ldots,n\}$.  Then we have 
$$
|A|+|B|=|A\bigcup B|=n.
$$
Note that $|A|\leq k$ and $|B|\leq m$, then $k-|A|\leq 0$ and $m-|B|\leq 0$. Since $m+k=n$,  we get 
$$
(k-|A|)+(k-|B|)=0,
$$
thus, we have $|A|= k$ and $|B|= m$.

For any integer $a \in [n]$, if $a\in A$, then we have  $\mu_C(a)=1$ by $|A|= k$. Since $A\bigcap B=\varnothing$, then $a\notin B$, thus, we know $\mu_{C^\perp}(n+1-a)=0$. Therefore, we have $\mu_C(a)+\mu_{C^\perp}(n+1-a)=1$. If  $a\in B$, similarly, we have $\mu_C(a)=0$ and $\mu_{C^\perp}(n+1-a)=1$, thus, we also obtain $\mu_C(a)+\mu_{C^\perp}(n+1-a)=1$. Therefore, we have 
$$
\mu_C(a)+\mu_{C^\perp}(n+1-a)=1
$$
for every $1\leq a \leq n$.
\end{proof} 

\begin{remark}
Although we have derived a necessary and sufficient condition under which the Wei-type duality relation for generalized symbol-pair weights of linear codes takes the same form as the classical Wei duality \cite{Wei}. However, the structural properties of  linear codes satisfying this condition are not yet fully characterized and merit further investigation.
\end{remark}

The following example demonstrates Corollary \ref{cor1}.
\begin{example}
Let $C$ be a $[5,2,2]_3$-linear code with a generator matrix 
$$
G=\left(\begin{array}{ccccc}
1& 0& 2& 0& 1\\
0& 1& 2& 0& 1\\
\end{array}
\right),
$$
and let $C^\perp$ be the ducal code of $C$. 
Using Magma, we have 
$$
\mathcal{D}_p(C)=\mset{3,5} ~\text{and}~\mathcal{D}_p(C^\perp)=\mset{2, 4, 5}
$$
Then, we know  
$$
\{n+1-d_p^s(C^\perp)~|~1\leq s \leq n-k\}
=\{6-d_p^s(C^\perp)~|~1\leq s \leq 3\}
=\{1,2,4\},$$ 
thus,
$$\{d_p^r(C)~|~1\leq r \leq 2\} \sqcup \{6-d_p^s(C^\perp)~|~1\leq s \leq 3\}=\{1,2,3,4,5\}.$$

Since $\mu_C(a)=|\{r\in [k]~|~d_p^r(C)=a\}|$,  we know 
$$
\mset{\mu_C(a)~|~1\leq a\leq 5}=\mset{0,0,1,0,1}
~\text{and}~
\mset{\mu_{C^\perp}(a)~|~1\leq a\leq 5}=\mset{0,1,0,1,1}.
$$
Hence, we  have  $\mu_C(a)+\mu_{C^\perp}(6-a)=1$ for all $1\leq a \leq 6$.

Since $P_C(a)=|\{r\in [k]~|~d_p^r(C)\leq a\}|$,  we get 
$$
\mset{P_C(a)~|~0\leq a \leq 5}=\mset{0,0,0,1,1,2}
~\text{and}~
\mset{P_{C^\perp}(a)~|~0\leq a \leq 5}=\mset{0,0,1,1,2,3}
$$
Thus, we obtain
$$
P_{C^\perp}(a)=P_C(5-a)+a-2
$$
for every $0\leq a \leq 5$.

By \cref{def:cyclic-rank}, we have
$$
\mset{F_C(a)~|~0\leq a \leq 5}=\mset{0, 1, 2, 2, 3, 3}.
$$
Note that $\mset{P_C(a)~|~0\leq a \leq 5}=\mset{0,0,0,1,1,2}$, then we obtain  $\delta_C(a)=0$ for all $0\leq a \leq 5$.

\end{example}
\section{Quotient compression for projectively periodic parity-check columns}

In this subsection, we investigate a class of linear codes with projectively periodic parity-check columns and derive a quotient-compression method to simplify the computation of their generalized symbol-pair weight hierarchies. First, we recall the definition of cyclic rank profile of a linear code.

Let $C$ be an $[n,k]_q$-linear code and let $H$ be a  parity-check matrix of $C$. For each subset $A\subseteq\Zn$,  the neighborhood rank of $A$ with respect to $C$ is defined by 
$$
 \nu_C(A)=|N(A)|-s_C(N(A)).
$$
By Lemma \ref{scs}, we know that $s_C(N(A))=|N(A)|-\rank(H_{N(A)})$. Thus, we  get 
$$
\nu_C(A)=\rank (H_{N(A)}).
$$
As in \cref{remark1}, the value of $\nu_C(A)$ is also independent of the choice of parity-check matrix.
Thus, the cyclic rank profile of  $C$ is 
$$
F_C(a)= \min_{\substack{A\subseteq\Zn\\|A|=a}}\nu_C(A)
=\min_{\substack{A\subseteq\Zn\\|A|=a}}\rank (H_{N(A)}).
$$
To reformulate the extremal characterization of generalized symbol-pair weights established by Liu and Pan \cite{LP}, we introduce the {\it generalized inverse} of the cyclic rank profile as follows.
For each integer $t$ with $0 \le t < n-k$, define
$$
\Phi_C(t)=\max\bigl\{a\in\mathbb{Z}_n~|~F_C(a)\le t\bigr\}.
$$
%
Since $F_C(0)=0$, the feasible set $\{a\in\mathbb{Z}_n~|~F_C(a)\le t\}$ contains $0$ and is therefore nonempty. Since $\{a\in\mathbb{Z}_n~|~F_C(a)\le t\} \subseteq \Zn$ is finite, we know that $\Phi_C(t)$ is well-defined.

In the following lemma, we provide a property of the cyclic rank profile.
\begin{lemma}\label{lem:F-monotone}
Assume the notation is as given above. Let $C$ be an $[n,k]_q$-linear code, then we have
$$
F_C(0)\leq F_C(1)\leq \cdots\leq F_C(n).
$$
\end{lemma}

\begin{proof}
Fix an integer $0\le a\leq n-1$.  Since there are only finitely many $(a+1)$-subsets of $\Zn$, we have that the minimum defining $F_C(a+1)$ is attained. Let $A$ be an $(a+1)$-subsets of $\Zn$ such that
$$
F_C(a+1)= \nu_C(A)=\rank (H_{N(A)}).
$$
Choose any element  $x\in A$ and let $B=A\setminus\{x\}$. Since
$B\subseteq A$,  we have  $B+1\subseteq A+1$. Hence,
$$
N(B)=B\cup(B+1)\subseteq A\cup(A+1)=N(A).
$$
Thus, we get
$$
\rank (H_{N(B)})\le \rank (H_{N(A)}).
$$
Note that $B$ is an $a$-subset of $\Zn$, by the definition of $F_C$, we have 
$$
F_C(a)\le\rank (H_{N(B)})\le\rank (H_{N(A)})=F_C(a+1).
$$
Therefore, we know   $F_C(a)\le F_C(a+1)$ for every $0\le a\leq n-1$.
\end{proof}

Liu and Pan \cite{LP} proposed the following method for determining the generalized symbol-pair weight hierarchy of a linear code from its generator matrix.


\begin{lemma}[Theorem A.2, \cite{LP}]\label{thm:exact}
Let $C$ be an $[n,k]_q$-linear code and let $m=n-k$.  For  $1\le r\le m$, we have $m-r$ lies in the domain  $\{0,\ldots,m-1\}$ of $\Phi_C$, and
$$
 d_p^r(C^\perp)=n-\Phi_C(m-r).
$$
Consequently, we get 
$$
d_p^r(C)=n-\Phi_{C^\perp}(k-r)
$$ 
for $1\leq r \leq k$.
\end{lemma}

\begin{remark}\label{remark2}
By Lemma \ref{thm:exact}, we know that the generalized symbol-pair weight hierarchy of a linear code $C$ can be determined from its generator matrix. Furthermore, by combining this result with \cref{main}, we can also determine the generalized symbol-pair weight hierarchy of its dual code $C^\perp$. 
Consequently, combining \cref{main} and  Lemma \ref{thm:exact}, we conclude that the generalized symbol-pair weight hierarchies of both $C$ and $C^\perp$ can be completely determined from either a generator matrix or a parity-check matrix of $C$.
\end{remark}

The following example illustrates Lemma \ref{thm:exact} and \cref{remark2}.
\begin{example}
Let $C$ be a $[7,3,4]_3$-linear code with a generator matrix
$$
G=\left(
\begin{array}{ccccc cc}
1& 0& 1& 0& 1& 0& 1\\
0& 1& 1& 0& 0& 1& 1\\
0& 0& 0& 1& 1& 1& 1
\end{array}
\right),
$$
then we know $m=n-k=4$.
Using Magma, we have that $C$ has a parity-check  matrix
$$
H=\left(
\begin{array}{ccccc cc}
1& 0& 0& 0& 0& 1& 1\\
0& 1& 0& 0& 1& 0& 1\\
0& 0& 1& 0& 1& 1& 0\\
0& 0& 0& 1& 1& 1& 1
\end{array}
\right).
$$
Then we get 
$$
\mset{\Phi_{C}(t)~|~0\leq t \leq 3}=\mset{0,0,1,3}.
$$
By Lemma \ref{thm:exact}, we have 
$$\begin{array}{c}
d_p^1(C^{\bot})=7-\Phi_{C}(4-1)=7-3=4,\\
d_p^2(C^{\bot})=7-\Phi_{C}(4-2)=7-1=6,\\
d_p^3(C^{\bot})=7-\Phi_{C}(4-3)=7-0=7,\\
d_p^4(C^{\bot})=7-\Phi_{C}(4-4)=7-0=7.\\
\end{array}
$$
Thus, 
$$
\mathcal{D}_p(C^\perp)=\mset{d_p^r(C^{\bot})~|~ 1\leq r\leq 4}=\mset{ 4,6,7,7},
$$
which is also check by Magma.

Since $G$ is a parity-check matrix of $C^\perp$, we get 
$$
\mset{\Phi_{C^\perp}(t)~|~0\leq t \leq 2}=\mset{0,0,2}.
$$
By \cref{thm:exact}, we know 
$$\begin{array}{c}
d_p^1(C)=7-\Phi_{C^\perp}(3-1)=7-2=5,\\
d_p^2(C)=7-\Phi_{C^\perp}(3-2)=7-0=7,\\
d_p^3(C)=7-\Phi_{C^\perp}(3-3)=7-0=7.
\end{array}
$$
Hence, $\mathcal{D}_p(C)=\mset{5,7,7}$, which is also verified by Magma. By Definition \ref{def:cyclic-rank}, we know 
$$
\mset{F_C(a)~|~0\leq a \leq 7}=\mset{ 0, 2, 3, 3, 4, 4, 4, 4}.
$$
Hence,
$$
\mset{\delta_C(a)~|~~0\leq a \leq 7}=\mset{0,-1,-1,0,0,0,1,0}.
$$
By \cref{main}, we obtain 
$$
\mset{\mu_{C^\perp}(a)~|~1\leq a \leq 4}=\mset{0,0,0,1,0,1,2}.
$$
Therefore, we have 
$$
\mathcal{D}_p(C^\perp)=\mset{4,6,7,7}.
$$
This result agrees with that obtained by the previous method.
\end{example}

Next, we investigate a class of linear codes with projectively periodic parity-check columns and provide a quotient-compression method for their cyclic rank profiles.  We begin by presenting some properties of this class of linear codes.

Let $C$ be an $[n,k]_q$-linear code and let $m=n-k$. Let
$$
H=[H_0,H_1,\ldots,H_{n-1}]
$$
be a parity-check matrix of $C$, which is a an full-rank $m\times n$ matrix.
Suppose that $n=dL$, where $d,L$ are positive integers, and
consider the residue projection
$$
\pi:\mathbb Z_n\longrightarrow\mathbb Z_d,
\qquad \pi(i)=i\bmod d.
$$
For each $j\in\mathbb Z_d$, the preimage of $j$ under $\pi$ is given by
$$
\Omega_j=\pi^{-1}(j)
=\{j,j+d,\ldots,j+(L-1)d\}.
$$
Thus, $|\Omega_j|=L$  for every $j\in\mathbb Z_d$.

Assume that there are vectors $\mathbf{h}_0,{\bf h}_1,\ldots,{\bf h}_{d-1}\in\mathbb F_q^m$
such that
\begin{equation}\label{eq:qcs}
\operatorname{span}_{\mathbb F_q}\{H_i\}
=\operatorname{span}_{\mathbb F_q}\{{\bf h}_{\pi(i)}\},
~i\in\mathbb Z_n.
\end{equation}
For each $j\in\mathbb Z_d$, this means that either 
$$
\mathbf{h}_j={\bf 0} ~\text{and}~ H_j={\bf 0} ~\text{for all}~ j \in \Omega_j
$$
or 
$$
\mathbf{h}_j\ne 0 ~\text{and}~ H_j=\lambda_j{\bf h}_j ~\text{for all}~ j \in \Omega_j,
$$
where $\lambda_j \in \F_q^{\ast}$.


Since $d\mid n$, the projection $\pi:\mathbb Z_n\to\mathbb Z_d$ is a group homomorphism. In particular, $\pi(i+1)=\pi(i)+1$ for every $i\in\mathbb Z_n$, which implies that $\pi(A+1)=\pi(A)+1$ for every subset $A\subseteq\mathbb Z_n$. Consequently, we obtain 
\begin{equation}\label{eq:piA}
\pi(N(A))
=\pi(A)\cup\pi(A+1)
=\pi(A)\cup(\pi(A)+1)
=N(\pi(A)).
\end{equation}


Next, we introduce the definition of rank function and profile on the quotient cycle.

\begin{definition}\label{def:qrp}
Assume the notation is as given above.  
Let  
\begin{eqnarray*}
\rho:2^{\mathbb Z_d}&\longrightarrow&\{0,1,\ldots,m\},\\
R&\mapsto&\dim_{\mathbb F_q} \operatorname{span}_{\mathbb F_q}\{\mathbf{h}_j~|~j\in R\},
\end{eqnarray*}
where $2^{\mathbb Z_d}$ denotes all the  subsets of ${\mathbb Z_d}$. The associated {\it quotient cyclic rank profile} is defined by
\begin{equation}\label{eq:qcrp}
\Gamma_\rho(s)
=\min_{\substack{R\subseteq\mathbb Z_d\\|R|=s}}
\rho\bigl(N(R)\bigr)~\text{for all}~ 0\le s\le d,
\end{equation}
where $N(R)=R\cup (R+1)$. In particular, $\Gamma_\rho(0)=0$ and $\Gamma_\rho(d)=\rho(\mathbb Z_d)=\rank(H)=m$.
\end{definition}


A subset $A\subseteq\mathbb Z_n$ is called a {\it lift set} of $R\subseteq\mathbb Z_d$ if its image under $\pi$ is $R$. The following lemma present a property of the lift set.
\begin{lemma}\label{lemma:a}
Assume the notation is as given above. Let $R\subseteq\mathbb Z_d$ with $|R|=s$ and let $0\le a\le n$ be an integer. There exists a lift set $A$ of $R$ with $|A|=a$ if and only if
$$
s\le a\le Ls.
$$
In particular, the empty subset of $\mathbb Z_d$ admits a unique lift, which is the empty set.
\end{lemma}

\begin{proof}
$\Rightarrow)$. Suppose there is a subset $A\subseteq \Zn$ such that $\pi(A)=R$ and $|A|=a$. Since $\pi(A)=R$, we know that, for any $j \in R$, there is an $i \in A$ such that $\pi(i)=j$. Hence, $A\cap \Omega_j \neq \varnothing$. We also know  $A \cap \Omega_j =\varnothing$ for any $j\notin R$. Therefore, we get  
$$
A=\bigsqcup_{j \in R}A \cap \Omega_j,
$$
where $\bigsqcup$ denotes the disjoint union. Hence, we obtain 
$$
a=|A|=|\bigsqcup_{j \in R}A \cap \Omega_j|=\sum_{j\in R}|A\cap\Omega_j|.
$$ 
Note that $|\Omega_j|=L$ for every $j\in R$, then we get that $1\le |A\cap\Omega_j|\le L$ for every $j \in R$. Thus, 
$$
s=|R|\leq \sum_{j \in R}|A\cap\Omega_j|=a\le L|R|=Ls.
$$

$\Leftarrow)$. Suppose that $s\le a\le Ls$ for every $0\leq s\leq d$. If $s=0$,  then $R=\varnothing$. Since $s\le a\le Ls$, we get  $a=0$, thus $A=\varnothing$. Suppose $s\geq 1$. For each $j\in R$, choose an elements $x_j \in \Omega_j$ and let 
$$
A_0=\{x_j~|~j \in R\}.
$$
Since $\Omega_i \cap \Omega_j =\varnothing$ for all $i\neq j \in R$, then $x_i\neq x_j$ for all $i\neq j \in R$. 
Thus, we get 
$$|A_0|=s~\text{ and}~ \pi(A_0)=R.$$ 
Let $U=\bigcup_{j\in R} \Omega_j$, then $|U|=Ls$, by the disjoint property of preimages. Hence, we have 
$$
|U\setminus A_0|=(L-1)s.
$$
Note that $s\le a\le Ls$, then we get  
$$
0\leq a-s\leq (L-1)s.
$$
Let $B$ be an $(a-s)$-subset of $U\setminus A_0$ and let $A=A_0\cup B$. Then we know $A_0 \cap B=\varnothing$ and
$$
|A|=|A_0|+|B|=s+(a-s)=a.
$$
Since $B\subseteq U$,  we get  $\pi(B)\subseteq R$. Note that $\pi(A_0)=R$,  then we have
$$
\pi(A)=\pi(A_0)\cup \pi(B)=R.
$$
Therefore, we obtain an $a$-subset $A \in \Zn$ such that $\pi(A)=R$.
\end{proof}

For fixed $a$ with $0\leq a \leq n$, Lemma \ref{lemma:a} shows that the possible values of $s=|\pi(A)|$, as $A$ ranges over the $a$-element subsets of
$\mathbb Z_n$, are precisely
$$
\left\lceil\frac aL\right\rceil
\le s\le\min\{a,d\}.
$$
Moreover, every quotient set of every cardinality in this range
admits such a lift set. In the following lemma, we provide a property of the quotient rank profile.

\begin{lemma}\label{lem:qrp}
Assume the notation is as given above, then we have 
$$
\Gamma_\rho(0)\leq \Gamma_\rho(1)\leq\cdots\leq\Gamma_\rho(d).
$$
\end{lemma}

\begin{proof}
Fix an integer $0\le s\leq d-1$. Since there are finitely many $(s+1)$-element subsets of $\mathbb Z_d$, we can choose a $s+1$-subset $R$ such that
$$
\rho\bigl(N(R)\bigr)=\Gamma_\rho(s+1).
$$
Choose any $x\in R$ and let $R'=R\setminus\{x\}$. Then we get $|R'|=s$ and
$$
N(R')=R'\cup(R'+1)\subseteq R\cup(R+1)=N(R).
$$
Hence, by Definition \ref{def:qrp}, we have $ \rho(N(R'))\leq\rho(N(R))$. Therefore, we know 
$$
\Gamma_\rho(s)
\le \rho\bigl(N(R')\bigr)
\le \rho\bigl(N(R)\bigr)
=\Gamma_\rho(s+1).
$$
\end{proof}

In the following theorem, we provide a relationship between cyclic rank profile and quotient cyclic rank profile.
\begin{theorem}\label{thm:qrp}
Assume the notation is as given above. Let $C$ be an $[n,k]_q$-linear code and let $H$ be a parity-check matrix of $C$. let $n=dL$ and suppose that condition \eqref{eq:qcs} holds, then we have 
\begin{equation}\label{eq:qpc}
F_C(a)
=\Gamma_\rho\!\left(\left\lceil\frac aL\right\rceil\right)~\text{for all}~ 0\le a\le n.
\end{equation}
\end{theorem}

\begin{proof}
For every subset $Y\subseteq\mathbb Z_n$, by the condition \eqref{eq:qcs}, we have 
$$
\operatorname{span}_{\mathbb F_q}\{H_i~|~i\in Y\}
=\operatorname{span}_{\mathbb F_q}\{\mathbf{h}_j~|~j\in\pi(Y)\}.
$$
For each $j\in\pi(Y)$, we know  $Y \cap \Omega_j\neq \varnothing$, thus we have 
$\operatorname{span}_{\mathbb F_q}\{H_i\}=\operatorname{span}_{\mathbb F_q}\{\mathbf{h}_j\}$
for every  $i \in Y\cap \Omega_j$. 
Then we get 
$$
\operatorname{rank}(H_Y)=\rho\bigl(\pi(Y)\bigr).
$$

Let $A\subseteq\mathbb Z_n$ and let $R=\pi(A)$. By Equation \eqref{eq:piA}, we have 
$$
\pi\bigl(N(A)\bigr)
=N\bigl(\pi(A)\bigr)
=N(R).
$$ 
Hence, we know 
\begin{equation}\label{eq:qnr}
\operatorname{rank}(H_{N(A)})
=\rho\bigl(N(R)\bigr).
\end{equation}

Fix an integer $a\in\{0,1,\ldots,n\}$. By Lemma~\ref{lemma:a}, we know that a subset $R\subseteq\mathbb Z_d$ admits a lift of size $a$ under $\pi$ if and only if
$$
|R|\leq a\leq L|R|.
$$
Thus, we get 
\begin{equation}\label{eq:R}
\left\lceil\frac aL\right\rceil
\le |R|\le\min\{a,d\}.
\end{equation}
This range is nonempty for every integer $a\in \{0,1,\ldots, n\}$, where $n=dL$.
For $1\leq a \leq n-1$, by Equality \eqref{eq:qnr} and Equality \eqref{eq:R}, we obtain 
$$
\begin{aligned}
F_C(a)
&=\min_{\substack{A\subseteq\mathbb Z_n\\|A|=a}}
  \rank(H_{N(A)})\\
&=\min_{\lceil \frac{a}{L}\rceil\le s\le\min\{a,d\}}
  \ \min_{\substack{R\subseteq\mathbb Z_d\\|R|=s}}
  \rho\bigl(N(R)\bigr)\\
&=\min_{\lceil \frac{a}{L}\rceil\le s\le\min\{a,d\}}\Gamma_\rho(s).
\end{aligned}
$$
By Lemma \ref{lem:qrp}, we get 
$$
\min_{\lceil \frac{a}{L}\rceil\le s\le\min\{a,d\}}\Gamma_\rho(s)=\Gamma_\rho(\lceil \frac{a}{L}\rceil).
$$
Thus, we have $F_C(a)=\Gamma_\rho(\lceil \frac{a}{L}\rceil)$.
For $a=0$, the only admissible quotient set is $\varnothing$, by the definition, we have   $F_C(0)=0=\Gamma_\rho(0)$.
For $a=n=dL$, the only admissible quotient set is $\mathbb Z_d$, by the definition, we know   $F_C(n)=n-k=\Gamma_\rho(d)$.

To sum up, we obtain 
$$F_C(a)=\Gamma_\rho(\lceil \frac{a}{L}\rceil)$$ 
for all $0\leq a \leq n$.
In particular, for each $s\in\{1,2,\ldots,d\}$, the cyclic rank profile $F_C$ is constant on the integer interval $[(s-1)L+1,sL]$, with value $\Gamma_\rho(s)$.
\end{proof}

The following theorem determines the generalized symbol-pair weight hierarchies of the dual codes of linear codes satisfying condition \eqref{eq:qcs}.
\begin{theorem}\label{thm:qgi}
Suppose that the hypotheses of Theorem \ref{thm:qrp} hold. Let $C$ be an $[n,k]_q$-linear code and let $C^\perp$ be the dual code of $C$. Let $n=dL$, $m=n-k$ and let
$$
\Phi_\rho(t)
=\max\{s\in \mathbb{Z}_d ~|~\Gamma_\rho(s)\le t\},
\quad 0\le t\le m-1.
$$
Then we have
\begin{equation*}
\Phi_C(t)=L\Phi_\rho(t)
\end{equation*}
for every $ 0\le t\le m-1$.
Consequently, for every  $ 1\le r\le m$, the generalized symbol-pair weights of $C^\perp$ satisfy
\begin{equation}\label{eq:qdpw}
d_p^r(C^\perp)
=n-L\Phi_\rho(m-r)
=L\bigl(d-\Phi_\rho(m-r)\bigr).
\end{equation}
\end{theorem}

\begin{proof}
Fix an integer $0\le t\le m-1$. Since $\Gamma_\rho(0)=0$,
then the set defining of $\Phi_\rho(t)$ is nonempty. Since $\Gamma_\rho(d)=m$ and $m>t$,  we have 
$0\le\Phi_\rho(t)\le d-1.$ By Lemma \ref{lem:qrp}, for every integer $s\in\{0,1,\ldots,d\}$, we get 
$$
\Gamma_\rho(s)\le t
\quad\Longleftrightarrow\quad
s\le\Phi_\rho(t).
$$

For any integers $u$ and $L>0$, we have 
$$
\lceil\frac{a}{L}\rceil\leq u 
\Longleftrightarrow \frac{a}{L}\leq u
\Longleftrightarrow a\leq Lu.
$$
By Theorem \ref{thm:qrp}, we obtain 
$$
\begin{aligned}
F_C(a)\le t
&\Longleftrightarrow
\Gamma_\rho\!\left(\left\lceil\frac aL\right\rceil\right)\le t\\
&\Longleftrightarrow
\left\lceil\frac aL\right\rceil\le\Phi_\rho(t)\\
&\Longleftrightarrow
a\le L\Phi_\rho(t),
\end{aligned}
$$
for every integer $0\le a\le n$.
Hence, we get 
$$
\{a\in \Zn~|~F_C(a)\le t\}
=\{0,1,2,\ldots,L\Phi_\rho(t)\}.
$$
Thus, for each $0\leq t\leq m-1$, we have 
\begin{equation}\label{eq:qis}
\Phi_C(t)
=\max\{a\in\Zn~|~F_C(a)\le t\}
=\max\{0,1,2,\ldots,L\Phi_\rho(t)\}
=L\Phi_\rho(t).
\end{equation}

For $1\le r\le m$, the integer $m-r\in \{0,1,\ldots,m-1\}$. By Lemma \ref{thm:exact} and Equation \eqref{eq:qis}, we know 
$$
d_p^r(C^\perp)
=n-\Phi_C(m-r)
=n-L\Phi_\rho(m-r).
$$
Note that  $n=dL$, then we have 
$$
d_p^r(C^\perp)=dL-L\Phi_\rho(m-r)=L(d-\Phi_\rho(m-r))
$$
for all $1\leq r \leq m$.
\end{proof}

\begin{remark}
In \cref{thm:qgi}, we show that the generalized symbol-pair weight hierarchy of the dual code of a linear code can be completely determined from the generalized inverse of the quotient rank profile $\Gamma_\rho$. In particular, Equation \eqref{eq:qdpw} implies that every generalized symbol-pair weight of the dual code is divisible by $L$.
\end{remark}

\section{Generalized symbol-pair weight hierarchies for three classes of linear codes}
In this section, we investigate the symbol-pair weights of simplex codes and Hamming codes with coordinates arranged in Singer-cycle order, as well as those of a family of cyclic codes. We explicitly determine their generalized symbol-pair weight hierarchies. We first introduce the definition of Singer-cycle ordering.

Suppose $k\ge 2$ be an integer and $n=\frac{q^k-1}{q-1}$. Let $\alpha$ be a primitive element of $\mathbb F_{q^k}$.  Let $\mathcal{B}=\{\beta_1,\beta_2,\ldots,\beta_k\}$ be a basis of $\mathbb{F}_{q^k}$ over $\mathbb{F}_q$. Let 
$$
H=[H_0,H_1,\ldots,H_{n-1}]~\text{and}~H_i=[\alpha^i]_{\mathcal{B}}~\text{for all}~0\leq i \leq n-1,
$$
where $[\alpha^i]_{\mathcal{B}}$ denotes the coordinate column vector of $\alpha^i$ with respect to the basis $\mathcal{B}$. We refer to this coordinate ordering as the {\it Singer-cycle ordering}. 
Since $\alpha$ is a primitive element of $\mathbb F_{q^k}$ and $n=\frac{q^k-1}{q-1}$, the elements
$$
1,\alpha,\alpha^2,\ldots,\alpha^{n-1}
$$
form a complete set of representatives of the $1$-dimensional $\mathbb F_q$-subspaces of $\mathbb F_{q^k}$. Consequently, their coordinate vectors with respect to the basis $\mathcal B$ represent all points of the projective space $\mathrm{PG}(k-1,q)$, each appearing exactly once \cite{Singer}.


In the following theorem, we  determine the generalized symbol-pair weight hierarchies of simplex codes whose coordinates are arranged in Singer-cycle order.
\begin{theorem}\label{thm:simplex}
Assume the notation is as given above. Let $k \geq 2$ be an integer and $n=\frac{q^k-1}{q-1}$.  
Let $\mathcal{S}_{q,k}$ be an $[n,k,q^{k-1}]_q$-simplex code whose generator matrix arranged with a Singer-cycle ordering. Then we have 
$$
\mathcal{D}_p(\mathcal{S}_{q,k})=\mset{\frac{q^k-q^{k-2}}{q-1},\frac{q^k-q^{k-3}}{q-1},
\ldots,\frac{q^k-q^{k-(k-1)}}{q-1},\frac{q^k-1}{q-1},\frac{q^k-1}{q-1}}.
$$
\end{theorem}

\begin{proof}
Suppose  $k\ge 2$ be an integer and $n=\frac{q^k-1}{q-1}$. Let $\alpha$ be a primitive element of $\mathbb F_{q^k}$ and let $\mathcal{B}=\{\beta_1,\beta_2,\ldots,\beta_k\}$ be a basis of $\mathbb{F}_{q^k}$ over $\mathbb{F}_q$. Let 
$$
H=[H_0,H_1,\ldots,H_{n-1}]~\text{and}~H_i=[\alpha^i]_{\mathcal{B}} ~ \text{for every}~ 0\leq i\leq n-1,
$$
where $[\alpha^i]_{\mathcal{B}}$ denotes the coordinate column vector of $\alpha^i$ with respect to the basis $\mathcal{B}$.
Let $C=\ker(H)$ and let $C^\perp$ be the dual code of $C$. 
Then we know that $H$ is a generator matrix of $C^\perp$ and $C^\perp$ is an $[n,k,q^{k-1}]_q$-simplex code.

Note that all columns of $H=[H_0,H_1,\ldots,H_{n-1}]$ are distinct. If the condition \eqref{eq:qcs} hold for some period $d$ with $1\le d<n$, then $H_d=H_0$, thus, we get  $\alpha^d=1$. This contradicts the fact that $\alpha$ is a primitive element of $\mathbb F_{q^k}$. Therefore, we know that 
$$
d=n, ~L=1, ~\pi=\operatorname{id}_{\mathbb{Z}_n}~\text{and}~H_i=\mathbf{h}_i~\text{for all}~ i \in \Zn.
$$
Although no nontrivial quotient compression is available in this case, the generalized symbol-pair weight hierarchy of $C^\perp$ can still be determined.

For every subset $R\subseteq \mathbb{Z}_n$, we have
$$
\rho(R)=\dim_{\mathbb F_q}\operatorname{span}_{\mathbb F_q}
\{\alpha^i~|~i\in R\},
$$
where exponent indices are taken modulo $n$. Hence, for all $0\leq s \leq n$ and $0\leq t \leq k-1$, we have
$$
\Gamma_\rho(s)=F_{C}(s) ~\text{and}~
\Phi_\rho(t)=\Phi_{C}(t).
$$
Since $\Gamma_\rho(0)=F_C(0)=0$, it suffices to consider $1\le s\le n$.

Let $U$ be a nonzero proper $\mathbb F_q$-subspace of $\mathbb F_{q^k}$ with $\dim_{\mathbb F_q}(U)=u$, where $1\le u\le k-1$.
We claim that
$$
\dim_{\F_q}(U\cap\alpha^{-1}U)\le u-1.
$$
Since $\alpha$ is a primitive element of $\mathbb{F}_{q^k}$,  we know $\dim(U)=\dim(\alpha^{-1}U)=u$. If $\dim_{\F_q}(U\cap\alpha^{-1}U)=u$,  we obtain $U=\alpha^{-1}U$, i.e., $\alpha U=U$. Since $1\leq u \leq k-1$, we have that $U$ has nonzero element. Let $0\neq v\in U$, by $\alpha U=U$, we get 
$$
\alpha^iv\in U ~\text{for all}~0\le i\le q^k-2.
$$ 
Hence, we obtain  $U=\F_{q^k}$, which contradicts the condition $u\leq k-1$. Then we get $\dim_{\F_q}(U\cap\alpha^{-1}U)\le u-1.$

Fix a subset $R\subseteq \mathbb{Z}_n$ with $|R|=s$. Let
$$
U=\Span_{\F_q}\{\alpha^i~|~i\in N(R)\} ~\text{and}~ u=\dim_{\F_q}(U).
$$
Suppose $u<k$. For every $i\in R$, we have $\alpha^i \in U$ and $\alpha^{i+1} \in U.$ Thus, we get  $\alpha^i\in\alpha^{-1}U$, where
$\alpha^{-1}U=\{\alpha^{-1}x~|~x\in U\}$. Therefore, we know 
$$
\{\alpha^i~|~i\in R\}\subseteq U\cap\alpha^{-1}U~\text{and}~
\dim_{\F_q}(U\cap\alpha^{-1}U)\le u-1.
$$

Note that a $v$-dimensional $\F_q$-space contains exactly
$\frac{q^v-1}{q-1}$ $1$-dimensional subspaces. Since the elements in the set $\{\alpha^i~|~i\in R\}$ are distinct and nonzero, we know that, for any  $V \in {\rm SUB}^r(\mathbb{F}_{q^k})$ with $r\leq u-1$,  $V$ has at most $\frac{q^{u-1}-1}{q-1}$ nonzero elements. Hence,
$$
s=|R|=|\{\alpha^i~|~i\in R\}|\leq \frac{q^{u-1}-1}{q-1},
$$
thus, we obtain  
$$
u\ge1+\lceil\log_q((q-1)s+1)\rceil.
$$
Therefore, we get   $u\ge\min\{k,1+\lceil\log_q((q-1)s+1)\rceil\}$ for all $u\leq k$.
Then we have 
$$
\rho(N(R))= u\ge\min\{k,1+\lceil\log_q((q-1)s+1)\rceil\}.
$$
Hence, we get 
\begin{equation}\label{eq:simplex1}
\Gamma_\rho(s)=\min_{\substack{R\subseteq\mathbb Z_n\\|R|=s}} \rho(N(R)) \ge\min\{k,1+\lceil\log_q((q-1)s+1)\rceil\}.
\end{equation}

Let 
$$
v=\min\{k,1+\lceil\log_q((q-1)s+1)\rceil\}.
$$
If $v=k$, then we have $\Gamma_\rho(s)\leq k=v$, since all columns belong to an $k$-dimensional vector space. By Equation \eqref{eq:simplex1}, we know  $\Gamma_\rho(s)=k=\min\{k,1+\lceil\log_q((q-1)s+1)\rceil\}$.

Suppose $v<k$.  Then we have $v=1+\lceil\log_q((q-1)s+1)\rceil$. Since $1\leq s\leq n$,  we get  $v\geq 2$.
Let
$$
U_v=\Span_{\F_q}\{1,\alpha,\ldots,\alpha^{v-1}\}
~\text{and}~
W_v=\Span_{\F_q}\{1,\alpha,\ldots,\alpha^{v-2}\}.
$$
Since $\alpha$ is a primitive element of $\F_{q^k}$, we know that
$$
\dim U_v=v,~ \dim W_v=v-1,~
W_v\subseteq U_v~\text{and}~\alpha W_v\subseteq U_v.
$$
Since $v=1+\lceil\log_q((q-1)s+1)\rceil$, we have $s\leq \frac{q^{v-1}-1}{q-1}$.
Note that $\dim (W_v)=v-1$, then $W_v$ has $\frac{q^{v-1}-1}{q-1}$ different projective points. Choose $s$ distinct projective points in $W_v$,  and let $R\subseteq\mathbb Z_n$ consist of their unique exponent indices under the bijection $i\mapsto\alpha^i$. Then we have $|R|=s$. For every $i\in R$, we know 
$$
\alpha^i\in W_v\subseteq U_v~\text{and}~
\alpha^{i+1}\in\alpha W_v\subseteq U_v.
$$
Then we obtain 
$$
\{\alpha^i~|~i \in N(R)\}\subseteq U_v.
$$
Hence, we get 
$$
\Gamma_\rho(s)\le\rho(N(R))\le v.
$$
Therefore, we know  $\Gamma_\rho(s) \leq v=\min\{k,1+\lceil\log_q((q-1)s+1)\rceil\}$. By Equation \eqref{eq:simplex1}, we have $\Gamma_\rho(s)= \min\{k,1+\lceil\log_q((q-1)s+1)\rceil\}$. Thus,
\begin{equation}\label{eq:min0}
\Gamma_\rho(0)=0~\text{and}~
\Gamma_\rho(s)=\min\{k,1+\lceil\log_q((q-1)s+1)\rceil\}~\text{for all}~1\le s\le n.
\end{equation}

Let
$$
\Phi_\rho(t)
=\max\{s\in \mathbb{Z}_n ~|~\Gamma_\rho(s)\le t\},
\quad 0\le t\le m-1,
$$
where $m=n-(n-k)=k$. By Equation \eqref{eq:min0}, we have $$\Phi_\rho(0)=\Phi_\rho(1)=0.$$ 
Suppose $2\leq t \leq k-1$. Since $t< k$, for every $s\ge1$,
we have
$$
\begin{aligned}
\Gamma_\rho(s)\le t
&\iff 1+\lceil\log_q((q-1)s+1)\rceil\le t\\
&\iff \lceil\log_q((q-1)s+1)\rceil\le t-1\\
&\iff (q-1)s+1\leq q^{t-1}\\
&\iff (q-1)s\leq  q^{t-1}-1\\
&\iff 1\le s\le \frac{q^{t-1}-1}{q-1}.
\end{aligned}
$$
Therefore, we know 
\begin{equation}\label{eq:simplex2}
\Phi_C(t)=\Phi_\rho(t)=
\begin{cases}
0,&t=0;\\
\frac{q^{t-1}-1}{q-1},&1\le t\le k-1.
\end{cases}
\end{equation} 

Note that $m=k$, $n=\frac{q^k-1}{q-1}$ and $L=1$, then we have 
$$
d_p^r(C^\perp)=n-\Phi_\rho(m-r)=\frac{q^k-1}{q-1}-\Phi_\rho(k-r),
$$
where $1\leq r \leq k$.
If $1\le r\le k-1$, then $1\le k-r\le k-1$ and
$$
\begin{aligned}
d_p^r(C^\perp)
&=\frac{q^k-1}{q-1}-\frac{q^{k-r-1}-1}{q-1}\\
&=\frac{q^k-q^{k-r-1}}{q-1}.
\end{aligned}
$$
If  $r=k$, then $\Phi_\rho(k-r)=\Phi_\rho(0)=0$. Hence,
$d_p^k(C^\perp)=\frac{q^k-1}{q-1}$.
Thus,
$$
d_p^r(C^\perp)=
\begin{cases}
\frac{q^k-q^{k-r-1}}{q-1},&1\le r\le k-1;\\
\frac{q^k-1}{q-1},&r=k.
\end{cases}
$$
Therefore, we obtain 
$$
\mathcal{D}_p(C^\perp)=\mset{\frac{q^k-q^{k-2}}{q-1},\frac{q^k-q^{k-3}}{q-1},
\ldots,\frac{q^k-q^{k-(k-1)}}{q-1},\frac{q^k-1}{q-1},\frac{q^k-1}{q-1}}.
$$
\end{proof}

\begin{remark}
In Theorem \ref{thm:simplex}, the generator matrix of a  simplex  code is constructed using the coordinate vectors of successive powers of a primitive element with respect to a basis of $\F_{q^k}$ over $\F_q$. Since the column ordering differs from that in Theorem $4.2$ of \cite{LP1}, the resulting simplex code has a different generalized symbol-pair weight hierarchy.
\end{remark}

The following example illustrates \cref{thm:simplex}.

\begin{example}\label{exam:simplex}
Suppose $q=2$ in \cref{thm:simplex}. Let $k_1=3$ and let $w$ be a primitive element of $\mathbb{F}_{2^3}$. Then $\{1,w,w^2\}$ be a basis of $\mathbb{F}_{2^3}$ over $\mathbb{F}_2$. Let $C_1$ be a $[7,3,4]_2$-simplex code with a generator matrix
$$
H_1=\left(\begin{array}{ccccc cc}
1& 0& 0& 1& 0& 1& 1\\
0& 1& 0& 1& 1& 1& 0\\
0& 0& 1& 0& 1& 1& 1
\end{array}\right).
$$
By \cref{thm:simplex}, we get 
$$
\mathcal{D}_p(C_1)=\mset{6,7,7},
$$
which is also verified by Magma.

Suppose $k_2=4$ and let $\alpha$ be a primitive element of $\F_{2^4}$. Then we have $\{1,\alpha,\alpha^2,\alpha^3\}$ is a basis of $\F_{2^4}$ over $\F_2$. Let $C_2$ be a $[15,4,8]_2$-simplex code with a generator matrix 
$$
H_2=\left(\begin{array}{ccccc ccccc ccccc}
1& 0& 0& 0& 1& 0& 0& 1& 1& 0& 1& 0& 1& 1& 1\\
0& 1& 0& 0& 1& 1& 0& 1& 0& 1& 1& 1& 1& 0& 0\\
0& 0& 1& 0& 0& 1& 1& 0& 1& 0& 1& 1& 1& 1& 0\\
0& 0& 0& 1& 0& 0& 1& 1& 0& 1& 0& 1& 1& 1& 1
\end{array}\right).
$$
 By  \cref{thm:simplex}, we obtain
$$
\mathcal{D}_p(C_2)=\mset{12,14,15,15},
$$
which is also checked by Magma.

\end{example}

In the following theorem, we determine the generalized symbol-pair weight hierarchies of Hamming codes using the simplex codes results in Theorem \ref{thm:simplex} and the method provided in Theorem \ref{main}.
\begin{theorem}\label{thm:Hamming}
Assume the notation is as given above. Suppose $k\geq 2$ and $n=\frac{q^k-1}{q-1}$. Let $\mathcal{H}_{q,k}$ be an $[n,n-k,3]_q$-Hamming code whose parity-check matrix has its columns ordered according to a Singer cycle. Suppose $h\geq 4$ be an integer, let $j_h$ be the unique nonnegative integer satisfying
$$
 2q^{j_h}+j_h\le h\le2q^{j_h+1}+j_h.
$$
Let
$$
\tau_{j}=\frac{q^j-1}{q-1}~\text{for all}~ j\geq 0,
$$
and let
$$
g_h=1+\left\lfloor\frac{(h-j_h)^2}{4}\right\rfloor+\tau_{j_h+1}.
$$
Then we have 
$$
\mathcal{D}_p(\mathcal{H}_{q,k})=
\begin{cases}
\mset{3}, &q=k=2;\\
\mset{4,5,\dots,n-1,n,n},  & k=2,\ q\ge 3; \\
\mset{5,6,\dots,n-1,n,n}, & k=3; \\
\Bigl(\{5,6,\dots,n-1\}\setminus \{g_h~|~4\le h\le k\}\Bigr) \cup \mset{n,n},  & k\ge 4.
\end{cases}
$$
\end{theorem}

\begin{proof}
By Theorem \ref{main}, we need to determine the cyclic rank profile of the simplex code defined in Theorem  \ref{thm:simplex}. Since this involves lengthy arguments, we present the proof in the appendix.
\end{proof}

The following example is demonstrates Theorem \ref{thm:Hamming}.

\begin{example}
Let $k_1=3$ and let $C_1$ be the $[7,4,3]_2$-Hamming code, which is the dual code of the $[7,3,4]_2$-simplex code  as defined in Example \ref{exam:simplex}. By Theorem \ref{thm:Hamming}, we have
$$
\mathcal{D}_p(C_1)=\mset{5,6,7,7},
$$
which is also checked by Magma.

Let $k_2=4$ and let $C_2$ be the $[15,11,3]_2$-Hamming code, which is the dual code of the $[15,4,8]_2$-simplex code as defined in Example \ref{exam:simplex}. By Theorem \ref{thm:Hamming}, we have
$$
\mathcal{D}_p(C_2)=\mset{5,7,8,9,10,11,12,13,14,15,15},
$$
which is also verified by Magma.
\end{example}

In the following theorem, we construct a family of cyclic codes that satisfying conditions \cref{thm:qrp} and  \cref{thm:qgi}. 

\begin{theorem}\label{thm:cyclic}
Suppose $q$ be a prime power and  $n$ be a positive integer.  Let $1\leq d\leq n$ with $d~|~n$ and $n=dL$. Let $g(x)=x^d-1$ and let
$$
\tilde{C}_{n,d}=\langle g(x)\rangle ~\text{and}~ C_{n,d}=\tilde{C}_{n,d}^\perp.
$$
Then we have 
$$
\mathcal{D}_p(C_{n,d})=\begin{cases}
\mset{n}, & d=1;\\
\mset{n,n}, & d=2;\\
\mset{2L,3L,\ldots, (d-1)L,n,n}, & d\geq 3.\\
\end{cases}
$$
\end{theorem}

\begin{proof}
Since $d~|~n$,  we know  $(x^d-1)~|~(x^n-1)$. Let $\tilde{C}_{n,d}=\langle x^d-1\rangle$ and let $C_{n,d}=\tilde{C}_{n,d}^\perp$. Hence, we get that $\tilde{C}_{n,d}$ is an $[n,n-d]_q$-cyclic code and $C_{n,d}$ is an $[n,d]_q$-cyclic code.

Let 
$$
\pi:\mathbb Z_n\longrightarrow\mathbb Z_d,
\qquad \pi(i)=i\bmod d.
$$
For each integer $j \in \mathbb{Z}_d$, let
$$
\Omega_j=\pi^{-1}(j)=\{j,j+d,j+2d,\ldots,i+(L-1)d\}.
$$
For a polynomial
$$
c(x)=\sum_{i=0}^{n-1}c_ix^i,
$$
we know 
$$
c(x)\equiv \sum_{j=0}^{d-1} \left(\sum_{v=0}^{L-1}c_{j+vd}\right)x^j\pmod{x^d-1},
$$
by $x^{j+vd}\equiv x^j \pmod{x^d-1}$.
Thus, a vector ${\bf c}=(c_0,c_1,\ldots,c_{n-1})\in\mathbb F_q^n$ is a codeword of $\tilde{C}_{n,d}$ if and only if
\begin{equation*}\label{eq:c}
\sum_{v=0}^{L-1}c_{j+vd}=0~\text{for all}~j=0,1,\ldots,d-1.
\end{equation*}
Consequently, we know that  $\tilde{C}_{n,d}$ has a  parity-check matrix 
\begin{equation}\label{eq:H}
H= (\underbrace{I_d\mid I_d\mid\cdots\mid I_d}_{L\text{ blocks}}),
\end{equation}
where $I_d$ denotes the $d\times d$ identity matrix.

Let $\{e_1,e_2,\ldots,e_d\}$ be a standard basis of $\mathbb{F}_q^d$. 
Since $H$ has the block structure given in Equation \eqref{eq:H}, its $i$-th column satisfies
$$
H_i=e_{\pi(i)},
$$
where $\pi(i)=i\bmod d$ and $e_{\pi(i)}$ denotes the corresponding standard basis vector of $\mathbb F_q^d$. Hence, the condition give in \eqref{eq:qcs} holds. For each subset  $R\subseteq \mathbb{Z}_d$,  we get
\begin{equation}\label{eq:rho1}
\rho(R)=\dim_{\mathbb F_q} \operatorname{span}_{\mathbb F_q}\{e_j~|~j \in R\}=|R|.
\end{equation}
Thus, we know
$$
\Gamma_\rho(s)
=\min_{\substack{R\subseteq\mathbb Z_d\\|R|=s}}
\rho\bigl(N(R)\bigr)
=\min_{\substack{R\subseteq\mathbb Z_d\\|R|=s}}|N(R)|.
$$
If $s=0$, then $R=\varnothing$, thus, $\Gamma_\rho(0)=0$. If $s=d$, then $R=\mathbb{Z}_d$. Hence we have $\Gamma_\rho(d)=d$. Suppose $1\leq s\leq d-1$. For any $s$-subset $R\subseteq \mathbb{Z}_d$, there exist a integer $j \in R$ satisfying $j+1\notin R$. Since $j\in R$,  we have $j+1 \in (R+1)\backslash R$. Thus, we get 
$$
|N(R)|=|R\cup(R+1)|\geq|R|+1=s+1.
$$
If $R$ is a cyclic interval, then $|N(R)|=s+1$.
Therefore, we obtain 
$$
\Gamma_\rho(s)=\begin{cases}
0,& s=0;\\
\min\{d,s+1\},&1\leq s \leq d.
\end{cases}
$$
By \cref{thm:qrp}, we have 
$$
F_{\tilde{C}_{n,d}}(0)=0~\text{and}~F_{\tilde{C}_{n,d}}(a)
=\min\{d,1+\lceil\frac{a}{L}\rceil\}
$$
for all $1\leq a\leq n$.

Let $t$ be an integer satisfying $0\leq t\leq d-1=m-1$. Since $\Gamma_\rho(d)=d>t$, the index $d$ does not belong to the admissible set $\{s\in \mathbb{Z}_d~|~\Gamma_\rho(s)\leq t\}$.
For every positive integer $s\leq d-1$, we have 
$$
\Gamma_\rho(s)\leq t\Longleftrightarrow s+1\leq t \Longleftrightarrow s\leq t-1.
$$
For $t\in\{0,1\}$, only $s=0$ satisfies the required condition.
Suppose $2\leq t\leq d-1$, then we get 
$$
\{\Gamma_\rho(s)\leq t\}=\{0,1,2,\ldots,t-1\},
$$
hence, we obtain 
\begin{equation}\label{eq:phi2}
\Phi_{\rho}(t)=\max\{s \in \mathbb{Z}_d~|~\Gamma_\rho(s)\leq t\}=\max\{0,1,2,\ldots,t-1\}=\max\{0,t-1\}.
\end{equation}
By Equation \eqref{eq:qis}, we know 
$$
\Phi_{\tilde{C}_{n,d}}(t)=L\Phi_{\rho}(t)=L\cdot \max\{0,t-1\}.
$$

Note that $m=n-(n-d)=d$, $n=Ld$ and $C_{n,d}=\tilde{C}_{n,d}^\perp$, by Equality \eqref{eq:qdpw} and Equality \eqref{eq:phi2}, we have
$$
d_p^r(C_{n,d})=L(d-\Phi_\rho(d-r-1))=L(d-\max\{0,d-r-1\})=L\cdot \min\{d,r+1\}. 
$$
Thus,
$$
d_p^r(C_{n,d})=\begin{cases}
L(r+1),&1\leq r\leq d-2;\\
n,& d-1\leq r\leq d.
\end{cases}
$$
Therefore, for $d=1$, we have $$\mathcal{D}_p(C_{n,d})=\mset{d_p^1(\tilde{C}_{n,d}^\perp)}=\mset{n}.$$ 
When $d=2$, we have 
$$
\mathcal{D}_p(C_{n,d})
=\mset{d_p^r(\tilde{C}_{n,d}^\perp)~|~r=1,2}=\mset{n,n}.
$$
For $d\geq 3$, we know 
$$
\mathcal{D}_p(C_{n,d})=\mset{d_p^r(\tilde{C}_{n,d}^\perp)~|~1\leq r\leq d}=\mset{2L,3L,\ldots,(d-1)L,n,n}.
$$
\end{proof}

The following example demonstrate  \cref{thm:cyclic}.
\begin{example}\label{ex:cyclic}

Let $q=4$ and $n=12$ in \cref{thm:cyclic}. For integers $i$ with  $1\leq i \leq 5$, let $d_i~|~n$  and let $n=d_iL_i$. For each $d_i$, where $1\leq i \leq 5$, let $C_i$ be the $[12,12-d_i]_4$-cyclic code generated by $g_i(x)=x^{d_i}-1$. Applying \cref{thm:cyclic}, we determine the generalized symbol-pair weight hierarchy of each dual code $C_i^\perp$. By Magma and \cref{thm:cyclic}, the parameters of both $C_i$ and $C_i^\perp$, as well as the generalized symbol-pair weight hierarchies of $C_i^\perp$ are listed in Table \ref{tab.cyclic}.

\begin{table}[H]
\centering
\begingroup
\caption{Parameters of  $C_i$  in Example~\ref{ex:cyclic}}\label{tab.cyclic}
\begin{tabular}{|c|c|c|c|c|c|}
\hline
$d_i$& $g_i(x)$&Parameters of $C_i$& Parameters of $C_i^\perp$ &$L_i$ &$\mathcal{D}_p(C_i^\perp)$ \\
\hline
$1$ & $x-1$ & $[12,11,2]_4$ & $[12,1,12]_4$ &$12$ & $\mset{12}$\\\hline
$2$ & $x^2-1$ & $[12,10,2]_4$ & $[12,2,6]_4$ &$6$ & $\mset{12,12}$\\\hline
$3$ & $x^3-1$ & $[12,9,2]_4$ & $[12,3,4]_4$ &$4$ & $\mset{8,12,12}$\\\hline
$4$ & $x^4-1$ & $[12,8,2]_4$ & $[12,4,3]_4$ &$3$ & $\mset{6,9,12,12}$\\\hline
$6$ & $x^6-1$ & $[12,6,2]_4$ & $[12,6,2]_4$ &$2$ & $\mset{4,6,8,10,12,12}$\\\hline
\end{tabular}
\endgroup
\end{table}

\end{example}

\section{Conclusion}
In this paper, we first established a  Wei-type duality relation between the generalized pair weight hierarchies of a linear code and its dual code.  Furthermore, we provided a  necessary and sufficient condition under which the Wei-type duality for generalized symbol-pair weights coincides in form with the classical Wei duality given in \cite{Wei}.
Second, we studied a quotient compression method for linear codes with projectively periodic parity-check columns, thereby determining the generalized symbol-pair weight hierarchies of their dual codes.
Finally, we obtained explicit formulas for the generalized symbol-pair weight hierarchies of simplex codes and Hamming codes with a Singer-cycle-induced coordinate ordering, as well as those of a family of cyclic codes.

\vskip 3mm

It is interesting to  investigate the generalized symbol-pair weight hierarchies of certain optimal linear codes.

\begin{appendices}
\section{Proof of Theorem \ref{thm:Hamming}}


In this section,  we provide the proof of Theorem \ref{thm:Hamming}.
First, we recall some basic concepts.

Suppose $q$ be a prime power and $k\ge 2$ be an integer and $n=\frac{q^k-1}{q-1}$. Let $\alpha$ be a primitive element of $\mathbb F_{q^k}$.  Let $\mathcal{B}=\{\beta_1,\beta_2,\ldots,\beta_k\}$ be a basis of $\mathbb{F}_{q^k}$ over $\mathbb{F}_q$. Let 
$$
H=[H_0,H_1,\ldots,H_{n-1}]~\text{and}~H_i=[\alpha^i]_{\mathcal{B}} ~ \text{for every}~ 0\leq i\leq n-1,
$$
where $[\alpha^i]_{\mathcal{B}}$ denotes the coordinate column vector of $\alpha^i$ with respect to the basis $\mathcal{B}$.

Let $C=\mathcal{S}_{q,k}$ with a generator matrix $H$ and let $C^\perp$ be the dual code of $C$. Next, we determine the generalized symbol-pair hierarchy of $C^\perp$ using the method given in \cref{main}.

Suppose $k\geq 2$. For every $0\leq j\leq k$, let $\tau_j=\frac{q^j-1}{q-1},$
then we have $n=\tau_k$. By \cref{thm:simplex}, we know that
$$
d_p^r(C)=
\begin{cases}
n-\tau_{k-r-1},&1\le r\le k-1;\\
n,&r=k.
\end{cases}
$$

Recall that, let $A\subseteq\Zn$,
$$
\nu_C(A)=|N(A)|-k+\rank (H_{N(A)^c}),
$$
$$
 F_C(a)=\min_{\substack{A\subseteq\mathbb{Z}_n\\|A|=a}}\nu_C(A),
 ~0\le a\le n,
$$
$$
\delta_C(a)=a-F_C(a)-P_C(a).
$$

Next, we provide some relevant notation. For any subset $A\subseteq\mathbb Z_n$, let
$$
c(A)=\bigl|\{i\in A~|~i-1\notin A\}\bigr|,
$$
where the indices are taken modulo $n$. For a nonempty proper subset $A$, $c(A)$ counts the number of cyclic runs of $A$. 
Moreover,
$$
w_p(A)=|A\cup (A-1)|=|A|+|(A-1)\backslash A|=|A|+|\{i\in A~|~i-1 \notin A\}|=|A|+c(A).
$$
For any $\mathbb F_q$-subspace $U$ of $\mathbb F_{q^k}$,  let
$E(U)=\{i\in\mathbb Z_n~|~\alpha^i\in U\}$. If $\dim_{\mathbb F_q}(U)=u$, then $|E(U)|=\tau_u=\frac{q^u-1}{q-1}$.
For integers $u,c\ge1$, let
$$
 B_{q,u}(c)
 =\min_{0\le v\le u}\left\{cv+\tau_{u-v}\right\}.
$$

In the following lemma, we provide a property of $ B_{q,u}(c)$.
\begin{lemma}\label{lem:capacity}
Let $1\le u<k$ and $c\ge1$ be integers, and let
$$
 V_u=\operatorname{Span}_{\mathbb F_q}
     \{1,\alpha,\ldots,\alpha^{u-1}\}.
$$
Then
\begin{equation*}\label{eq:run-capacity}
\begin{aligned}
 \max_{\substack{
 U\le\mathbb F_{q^k}\\
 \dim_{\mathbb F_q}(U)=u}}
 \ \max_{\substack{
 A\subseteq E(U)\\
 c(A)\le c}}
 |A|
 &=\max_{\substack{
 A\subseteq E(V_u)\\
 c(A)\le c}}
 |A|=B_{q,u}(c).
\end{aligned}
\end{equation*}
In particular, for every integer $a$ satisfying $0\le a\le B_{q,u}(c)$, there exists a subset $A\subseteq E(V_u)$ such that
$$
 |A|=a ~ \text{and}~ c(A)\le c.
$$
\end{lemma}

\begin{proof}
Fix a subspace $U$ of $\mathbb F_{q^k}$ with $\dim U=u$, where $1\le u<k$, by proof of \cref{thm:simplex}, we know  
\begin{equation}\label{eq:dim}
\dim_{\F_q}(U\cap\alpha^{-1}U)\le u-1.
\end{equation}
Let
$$
 W_t(U)=\bigcap_{j=0}^{t-1}\alpha^{-j}U,
 \qquad t\ge1.
$$
Thus,
$$
 x\in W_t(U)
 \quad\Longleftrightarrow\quad
 x,\alpha x,\ldots,\alpha^{t-1}x\in U,
$$
and
$$
 W_{t+1}(U)=W_t(U)\cap\alpha^{-1}W_t(U).
$$
Since $U \subseteq W_t$ for every $t\geq 1$,  we know that  $W_t(U)$ is a proper subspace. By Equation \eqref{eq:dim}, we get 
$$
 \dim W_t(U)\le\max\{u-t+1,0\}~\text{for all} ~t\ge1.
$$

Since $E(U)=\{i\in\mathbb Z_n~|~\alpha^i\in U\}\subseteq \Zn$ and $1\le u<k$, we know $\varnothing \neq E(U)\subsetneq \Zn$. Let $I_1,I_2,\ldots,I_M$ denote the cyclic runs of $E(U)$, arranged in nonincreasing order of their lengths.  Let $L_i=|I_i|$ for $1\le i\le M$, then we have 
$$
L_1\ge L_2\ge\cdots\ge L_M>0.
$$
For convenience, set $L_i=0$ for all $i>M$.

For an integer $a$, let 
$$
(a)_+=\max\{a,0\}.
$$
For each integer $v$ with $0\le v\le u$, we consider all cyclic intervals of length $v+1$ contained in $E(U)$. Each cyclic run of length $L_i$ contains exactly $(L_i-v)_+$ such starting positions. 
Hence, the total number of these intervals is
$$
 \sum_{i=1}^{M}(L_i-v)_+.
$$

Next, we count these cyclic intervals using $W_{v+1}(U)$.
Since $\alpha^n\in\mathbb F_q^*$, for every integers $0\leq i,j\leq n$, we have
$$
 \alpha^{(i+j)\mod n}\in U
 \quad\Longleftrightarrow\quad
 \alpha^{i+j}\in U.
$$
Thus,
$$
 \{i,i+1,\ldots,i+v\}\subseteq E(U)
 \quad\Longleftrightarrow\quad
 \alpha^i\in W_{v+1}(U),
$$
where the indices are taken modulo $n$.
Since $\alpha$ is a primitive element of $\F_{q^k}$,  we know that 
the elements $1,\alpha,\ldots,\alpha^{n-1}$ form a complete set of representatives of the $1$-dimensional $\mathbb F_q$-subspaces of $\mathbb F_{q^k}$. Thus, the number of cyclic intervals of length $v+1$ contained in $E(U)$ is $\tau_{\dim W_{v+1}(U)}$. Hence, we obtain
\begin{equation}\label{eq:u1}
\sum_{i=1}^{M}(L_i-v)_+=\tau_{\dim W_{v+1}(U)}\le \tau_{u-v}~\text{for all}~0\le v\le u.
\end{equation}
If $v=u$, then we know  
$$
 \sum_{i=1}^{M}(L_i-u)_+=0,
$$
by $ \tau_{0}=0$. Hence every cyclic run of $E(U)$ has length at most $u$.

We claim that
\begin{equation}\label{sum1}
\max_{\substack{A\subseteq E(U)\\c(A)\le c}}|A|
=\sum_{i=1}^{c}L_i.
\end{equation}
Indeed, every cyclic run of a subset $A\subseteq E(U)$ is contained in some cyclic run of $E(U)$. If $c(A)\le c$, then $A$ intersects at most $c$ distinct cyclic runs of $E(U)$. Then we have 
$$
|A|\le\sum_{i=1}^{c}L_i~\text{and}~
\max_{\substack{A\subseteq E(U)\\c(A)\le c}}|A|\leq\sum_{i=1}^{c}L_i.
$$
Conversely, let $r=\min\{c,M\}$ and $A_0=\bigcup_{i=1}^rI_i$. Then we have  that $A_0\subseteq E(U)$, $r\leq c$ and 
$|A_0|=|\bigcup_{i=1}^rI_i|=\sum_{i=1}^{r}L_i=\sum_{i=1}^{c}L_i$, by $L_i=0$ for $i>M$. Thus, we  know 
$$
\max_{\substack{A\subseteq E(U)\\c(A)\le c}}|A|
\geq |A_0|=\sum_{i=1}^{c}L_i.
$$
Therefore, we obtain Equation \eqref{sum1}.

Next, we prove that
\begin{equation}\label{eq:L1}
 \sum_{i=1}^{c}L_i
 =
 \min_{v\in \mathbb{Z}_u}
 \left(
 cv+\sum_{i=1}^{M}(L_i-v)_+
 \right).
\end{equation}
For every admissible $v$, we have 
$$
\sum_{i=1}^{c}L_i
\le\sum_{i=1}^{c}[v+(L_i-v)_+]
= cv+\sum_{i=1}^{c}(L_i-v)_+
\le cv+\sum_{i=1}^{M}(L_i-v)_+.
$$
Since $L_i\ge L_c$ for $i\le c$ and $L_i\le L_c$ for $i>c$,  we know that the equality holds when $v=L_c\in\{0,1,\ldots,u\}$. Hence, we obtain Equation \eqref{eq:L1}.

Therefore, by Equation \eqref{sum1} and Equation \eqref{eq:L1}, we know
$$
\begin{aligned}
 \max_{\substack{A\subseteq E(U)\\c(A)\le c}}|A|
 =\sum_{i=1}^{c}L_i
 =\min_{v\in \mathbb{Z}_u}
   \left(cv+\sum_{i=1}^{M}(L_i-v)_+\right)
 \le\min_{v\in\mathbb{Z}_u}\bigl(cv+\tau_{u-v}\bigr)
 =B_{q,u}(c).
\end{aligned}
$$
Thus,
\begin{equation}\label{eq:bound1}
\max_{\substack{U\le\mathbb F_{q^k}\\\dim_{\mathbb F_q}U=u}}
 \ \max_{\substack{A\subseteq E(U)\\c(A)\le c}}|A| \leq B_{q,u}(c).
\end{equation}

Let $V_0=\{0\}$ and let
$$
V_j=\operatorname{Span}_{\mathbb F_q}\{1,\alpha,\ldots,\alpha^{j-1}\},
$$
for $1\le j\le u$. 
We claim that
$$
 V_j\cap\alpha^{-1}V_j=V_{j-1}~\text{for all}~ 1\le j\le u.
$$
Indeed, let
$$
x=\sum_{t=0}^{j-1}x_t\alpha^t\in V_j,
~\text{where}~x_t\in\mathbb F_q.
$$
Then $\alpha x=\sum_{t=0}^{j-1}x_t\alpha^{t+1}.$
Since $j\le u<k $, the elements $1,\alpha,\ldots,\alpha^j$ are linearly independent over $\mathbb F_q$. Thus,
$$
\alpha x\in V_j
\Longleftrightarrow x_{j-1}=0
\Longleftrightarrow x\in V_{j-1}.
$$
Therefore, we know $V_j\cap\alpha^{-1}V_j=V_{j-1}$ for all $1\le j\le u$.

Since $W_t(U)=\bigcap_{j=0}^{t-1}\alpha^{-j}U$, where $U\in {\rm SUB}^u(\F_{q^k})$ with $1\leq u <k$, we obtain 
$$
 W_t(V_u)=V_{\max\{u-t+1,0\}}~\text{for all}~ t\ge 1.
$$
In particular,
$$
 \dim (W_{v+1}(V_u))=u-v~\text{for all}~ 0\le v\le u.
$$

Let $\tilde{L}_1\ge \tilde{L}_2\ge\cdots$ denote the lengths of the cyclic runs of $E(V_u)$, with zeros appended as before.
By Equation \eqref{eq:u1}, we have 
$$
\sum_i(\tilde{L}_i-v)_+=\tau_{\dim (W_{v+1}(V_u))}=\tau_{u-v}~\text{for all}~0\le v\le u.
$$
Therefore, we obtain 
\begin{equation*}\label{eq:max2}
\begin{aligned}
\max_{\substack{A\subseteq E(V_u)\\c(A)\le c}}|A|
=\sum_{i=1}^{c}\tilde{L}_i
=\min_{v\in\mathbb{Z}_u}
 \left(cv+\sum_i(\tilde{L}_i-v)_+\right)
=\min_{v\in\mathbb{Z}_u}
 \bigl(cv+Q_{u-v}\bigr)
 &=B_{q,u}(c).
\end{aligned}
\end{equation*}
Since $V_u$ is  an admissible $u$-dimensional subspace,
the upper bound in Equation \eqref{eq:bound1} is attained. Hence,
\begin{equation}\label{eq:max1}
 \max_{\substack{
 U\le\mathbb F_{q^k}\\
 \dim_{\mathbb F_q}U=u}}
 \ \max_{\substack{
 A\subseteq E(U)\\
 c(A)\le c}}
 |A|
 =\max_{\substack{
 A\subseteq E(V_u)\\
 c(A)\le c}}
 |A|
 =B_{q,u}(c).
\end{equation}

Next, we  prove the final assertion. Let $a$ be an integer with $0\le a\le B_{q,u}(c)$. For $a=0$, let $A=\varnothing$.
Suppose $s>0$. Let $t=\min\{c,c(E(V_u))\}$ and let $J_1,J_2,\ldots,J_t$ be the longest $t$ cyclic runs of $E(V_u)$, arranged in nonincreasing order of their lengths. By Equation \eqref{eq:max1}, we have 
$$
 \sum_{i=1}^{t}|J_i|=B_{q,u}(c).
$$
Let $j$ be the smallest index such that $a\le\sum_{i=1}^{j}|J_i|$.
Then we have
$$
 1\le a-\sum_{i=1}^{j-1}|J_i|\le |J_j|.
$$
Let $J'_j$ denote the initial consecutive segment of $J_j$ of length
$s-\sum_{i=1}^{j-1}|J_i|,$ and let
$$
 A=J_1\cup\cdots\cup J_{j-1}\cup J'_j.
$$
Then we know $A\subseteq E(V_u)$ and $|A|=a.$
Since each selected subset is a consecutive segment of a distinct cyclic run of $E(V_u)$, hence,
$$
 c(A)\le j\le t\le c.
$$
\end{proof}

%
%
%
%

In the following proposition, we provide a property of the cyclic rank profile and the correction function.
\begin{proposition}
Assume the notation is as given above. Suppose $u,c$ are integers. Let $C$ be an $[n,k]_q$-linear code. For $1\le a\le n-1$, we have
\begin{equation}\label{eq:F01}
\begin{aligned}
 F_C(a)
 =a-k+\min\left\{n-a,\ k+1,\
 \min_{\substack{u,c\ge2\\u+c\le k}}
 \max\left\{u+c,\ n-a+u-B_{q,u}(c)\right\}
 \right\}.
\end{aligned}
\end{equation}
Consequently,
\begin{equation}\label{eq:delta01}
\begin{aligned}
 \delta_C(a)
 =k-P_C(a)-\min\left\{
 n-a,\ k+1,\ \min_{\substack{u,c\ge2\\u+c\le k}}
 \max\left\{u+c,\ n-a+u-B_{q,u}(c)\right\}
 \right\}.
\end{aligned}
\end{equation}
If $k<4$, the minimum over $(u,c)$ is omitted.
\end{proposition}

\begin{proof}
Fix an integer $1\le a\le n-1$. Let $b=n-a$ and let $m=n-k$ . For an $a$-subset $A\subseteq\mathbb Z_n$, let $T_A=N(A)^c.$
By the definition of $\nu_C$, we have 
$$
\begin{aligned}
 \nu_C(A)
 =n-|T_A|-k+\rank(H_{T_A})
 =m-\bigl(|T_A|-\rank(H_{T_A})\bigr).
\end{aligned}
$$
Thus,
\begin{equation}\label{eq:F11}
 m-F_C(a)
 =\max_{\substack{A\subseteq\mathbb Z_n\\|A|=a}}
 \bigl(|T_A|-\rank(H_{T_A})\bigr).
\end{equation}

For every $i\in A$, we have $i \notin T_A$ and $i+1 \notin T_A$.
Hence,
$$
 T_A\cup(T_A-1)\subseteq A^c,
$$
which implies $w_p(T_A)\le |A^c|=b$. Conversely, suppose $T\subseteq\mathbb Z_n$ such that $w_p(T)\le b$. Let $S=(\Supp_p(T))^c=(T\cup(T-1))^c$, then we have 
$$
|S|=|\mathbb Z_n\setminus\bigl(T\cup(T-1)\bigr)|\ge n-b=a.
$$
Let $A$ be an $a$-subset of $S$. For every $i\in A$, we have $i\notin T$ and $i+1\notin T$. Thus, $N(A)\cap T=\varnothing$ and
$$
 T\subseteq N(A)^c=T_A.
$$
If $T\subseteq T'\subseteq \mathbb{Z}_n$, then we have
$$
 \rank(H_{T'})\le \rank(H_T)+|T'\setminus T|,
$$
thus,
$$
 |T'|-\rank(H_{T'})\ge |T|-\rank(H_T).
$$
Therefore, we know that the value of $|T|-\rank (H_T)$ is nondecreasing under inclusion.
By Equation \eqref{eq:F11}, we obtain 
\begin{equation}\label{eq:F12}
 m-F_C(a)
 =\max_{\substack{
 T\subseteq\mathbb Z_n\\
 w_p(T)\le b}}
 \bigl(|T|-\operatorname{rank}(H_T)\bigr).
\end{equation}

If $T=\varnothing$, then 
$$
|T|-\rank(H_T)=0.
$$
Suppose $\varnothing \neq T\subseteq \mathbb{Z}_n$  with $w_p(T)\le b$ and $|T|=t\geq 1$. Let $u=\rank(H_T)$ and $c=c(T)$. Since $w_p(T)\le b<n$, we have $T \subsetneq \mathbb{Z}_n$. Since $t+c=w_p(T)\le b,$
we have $t-u\leq b-c-u$.
If $u=k$, then we get
$$
 t-u\le b-k-c\le b-k-1,
$$
by $c\ge1$.
Suppose $u<k$,  let
$$
U=\operatorname{Span}_{\mathbb F_q}\{\alpha^i~|~i\in T\}.
$$
Then $\dim (U)=u$ and $T\subseteq E(U)$. Since the columns of $H$ are nonzero and pairwise projectively distinct,  we obtain  $u\ge 2$.
We claim that $c\ge2$. Indeed, if $c=1$, by Lemma~\ref{lem:capacity}, we get 
$$
 t=|T|\le B_{q,u}=\min_{0\le v\le u}\left\{v+\tau_{u-v}\right\}=u.
$$
Since $|T|=\rank(H_T)+\dim(\ker(H_T))=u+\dim(\ker(H_T))$,  we have 
$\dim(\ker(H_T))\leq 0$, which is a contradiction.

If $u+c\ge k+1$, then
$$
 t-u\le b-u-c\le b-k-1.
$$
Otherwise, $u,c\ge2$ and $u+c\le k$. By Lemma~\ref{lem:capacity}, we have $t\le B_{q,u}(c).$
Hence,
$$
 t-u\le\min\left\{B_{q,u}(c)-u,\ b-u-c\right\},
$$
by $t-u\leq b-c-u$.
To sum up, we obtain 
\begin{equation}\label{eq:F20}
\begin{aligned}
 m-F_C(a)
 \le
 \max\left\{
 0,\ b-k-1,\
 \max_{\substack{u,c\ge2\\u+c\le k}}
 \min\left\{B_{q,u}(c)-u,\ b-u-c\right\}
 \right\}.
\end{aligned}
\end{equation}
When $k<4$, the minimum over $(u,c)$ is omitted.

Next, we prove the reverse inequality.  If $b-k-1>0$, let
$T=\{0,1,\ldots,b-2\}$.
Since $T$ contains the first $k$ independent columns of $H$, we have 
$\rank(H_T)=k.$ We also know that  $w_p(T)=b$ and $|T|-\rank(H_T)=b-k-1.$
Fix integers $u,c\ge2$ with $u+c\le k$.  Suppose
$$
 r_0=\min\left\{B_{q,u}(c)-u,\ b-u-c\right\}>0.
$$
Since $u+c\le k$ and $c\ge 2$, we have $u<k$.
Note that $u+r_0\le B_{q,u}(c),$
by Lemma~\ref{lem:capacity}, we know that there exists a set $T\subseteq E(V_u)$ satisfying
$$
 |T|=u+r_0~\text{and}~c(T)\le c.
$$
Since all columns indexed by $T$ lie in $V_u$,   we know $\rank(H_T)\le u$.  Thus,
$$
 |T|-\rank(H_T)\ge r_0
$$
and
$$
 w_p(T)=|T|+c(T)\le u+r_0+c\le b,
$$
by $r_0\leq b-u-c$.
Thus $T$ is admissible in Equation \eqref{eq:F12}. Combining these constructions with the empty-set case, we obtain
\begin{equation}\label{eq:F-11}
\begin{aligned}
 m-F_C(a)
 =\max\left\{
 0,\ b-k-1,\
 \max_{\substack{u,c\ge2\\u+c\le k}}
 \min\left\{B_{q,u}(c)-u,\ b-u-c\right\}
 \right\}.
\end{aligned}
\end{equation}

Since $m=n-k$ and $b=n-a$,  we have 
$$
\begin{aligned}
F_C(a)&=n-k-\max\left\{0,\ b-k-1,\
 \max_{\substack{u,c\ge2\\u+c\le k}}
 \min\left\{B_{q,u}(c)-u,\ b-u-c\right\}
 \right\}\\
 &=a-k+\min\left\{n-a,\ k+1,\
 \min_{\substack{u,c\ge2\\u+c\le k}}
 \max\left\{u+c,\ n-a+u-B_{q,u}(c)\right\}
 \right\}.
 \end{aligned}
$$

Note that
$$
 \delta_C(a)=a-F_C(a)-P_C(a),
$$
then we obtain Equation \eqref{eq:delta01}.
\end{proof}

\begin{lemma}
Assume the notation is as given above. For each integer $h\ge4$, let
\begin{equation}\label{eq:gh1}
 g_h=h+1+\max_{\substack{u,c\ge2\\u+c\le h}}\bigl(B_{q,u}(c)-u\bigr).
\end{equation}
Let $j_h$ be the unique nonnegative integer satisfying
\begin{equation}\label{eq:jh1}
 2q^{j_h}+j_h\le h\le2q^{j_h+1}+j_h.
\end{equation}
Then we have
\begin{equation}\label{eq:gh-value}
g_h=1+\left\lfloor\frac{(h-j_h)^2}{4}\right\rfloor
                   +\tau_{j_h+1}.
\end{equation}
Furthermore, $g_4=6$ and $g_{h+1}>g_h$ for all $h\ge4$.
\end{lemma}

\begin{proof}
For every integer $j\ge0$, the integer intervals
$$
[2q^j+j,\,2q^{j+1}+j]
\quad\text{and}\quad
[2q^{j+1}+j+1,\,2q^{j+2}+j+1]
$$
are disjoint and consecutive, by $2q^{j+1}+j+1=(2q^{j+1}+j)+1.$ Thus, they form a partition of the integers greater than or equal to $2$. Therefore, $j_h$ exists and is unique. 

Let $j=j_h$ and $w=h-j-2$. If $j=0$, then $w=h-2\ge2$. Otherwise, by the definition of $j_h$, we have $h\ge2q^j+j$. Hence $w\ge2q^j-2\ge2$. Thus, $w\ge2$ for all $h\ge4$.
We claim that
\begin{equation}\label{eq:B-u}
 \max_{\substack{u,c\ge2\\u+c\le h}}(B_{q,u}(c)-u)
 =\left\lfloor\frac{w^2}{4}\right\rfloor+\tau_{j+1}-j-1,
\end{equation}
where $B_{q,u}(c)=\min_{0\le v\le u}\{cv+\tau_{u-v}\}$.
If $u\ge j+1$, let $v=u-j-1$, then we get 
\begin{align*}
 B_{q,u}(c)-u
 &\le c(u-j-1)+\tau_{j+1}-u\\
 &=(c-1)(u-j-1)+\tau_{j+1}-j-1\\
 &\le\left\lfloor\frac{w^2}{4}\right\rfloor+\tau_{j+1}-j-1.
\end{align*}
For the last step, the nonnegative integers $x=c-1$ and
$y=u-j-1$ satisfy $x+y=u+c-j-2\leq h-j-2=w$, and
$4xy\le(x+y)^2\le w^2$.

If $u\le j$, by Lemma \ref{lem:capacity}, we have $B_{q,u}(c)\le\tau_u$. Since $\tau_t-t$ is nondecreasing, with successive differences $q^t-1\ge0$,   we obtain 
$$
 B_{q,u}(c)-u\le\tau_j-j
 \le \tau_j-j+\left\lfloor\frac{w^2}{4}\right\rfloor+ q^j-1
 =\left\lfloor\frac{w^2}{4}\right\rfloor+\tau_{j+1}-j-1,
$$
by $\lfloor w^2/4\rfloor+q^j-1\ge0$. This establishes the upper bound in Equation \eqref{eq:B-u}.

Let
\begin{equation}\label{eq:cw}
 c=1+\left\lfloor\frac w2\right\rfloor~\text{and}~
  u=j+1+\left\lceil\frac w2\right\rceil.
\end{equation}
Then we get that $u,c\ge2$, $u+c=h$ and
$$
 q^j\le c=\left\lfloor\frac{h-j}{2}\right\rfloor\le q^{j+1},
$$
by Equation \eqref{eq:jh1}. Let $f(v)=cv+\tau_{u-v}$ for $0\le v<u$, then we know 
$$
\Delta f(v)= f(v+1)-f(v)=c-q^{u-v-1},
$$
which are increasing in $v$. Let $v_0=u-j-1$,  we get 
$$
\Delta f(v_0-1)=f(v_0)-f(v_0-1)=c-q^{j+1}\le0~\text{and}~
\Delta f(v_0)=f(v_0+1)-f(v_0)=c-q^j\ge0.
$$
Thus, $f(v_0)=\min_{0\leq v\leq u}f(v)=B_{q,u}(c)$.
Hence, we have
$$
 B_{q,u}(c)-u=f(v_0)-u
 =(c-1)(u-j-1)+\tau_{j+1}-j-1
 =\left\lfloor\frac{w^2}{4}\right\rfloor+\tau_{j+1}-j-1.
$$
Therefore, we obtain Equation \eqref{eq:B-u}.

Since 
$$
 \left\lfloor\frac{(h-j-2)^2}{4}\right\rfloor
 =\left\lfloor\frac{(h-j)^2}{4}\right\rfloor-(h-j)+1,
$$
by Equation \eqref{eq:gh1}, we obtain Equation  \eqref{eq:gh-value}.

When $h=4$, the only feasible pair in \eqref{eq:gh1} is $(u,c)=(2,2)$, thus, $g_4=5+(3-2)=6.$
As $h$ increases, the feasible set in the maximization expands, so the maximum is nondecreasing. Therefore, $g_{h+1}\ge g_h+1.$
\end{proof}

For each integer $k\ge2$, let
\begin{equation}\label{eq:Mqk}
 M_{p,k}=
\left(\{1,2,\ldots,\min\{4,k+1\}\}\cup\{g_h~|~4\le h\le k\}\right)
\cap\{1,2,\ldots,n-1\},
\end{equation}
where the set $\{g_h~|~4\le h\le k\}=\varnothing$ when $k<4$.

\begin{lemma}\label{lem:Mpk2}
Assume the notation is as given above. Then we have
$$
|M_{p,k}|=
\begin{cases}
2, & \text{if } (q,k)=(2,2),\\
k+1, & \text{otherwise}.
\end{cases}
$$
\end{lemma}

\begin{proof}
Suppose  $k\ge4$. Since $g_4=6$ and the sequence $g_4,g_5,\ldots,g_k$ is strictly increasing, we know that these elements are pairwise distinct and greater than $4$. For every feasible pair $(u,c)$ in Equation \eqref{eq:gh1} with $h=k$, we have $2\le u\le k-2$ and
$B_{q,u}(c)\le\tau_u\le\tau_{k-2}$. Hence,
$$
g_k\le k+1+\tau_{k-2}-2
=k-1+\tau_{k-2}<\tau_k=n,
$$
by $\tau_k-\tau_{k-2}=q^{k-2}+q^{k-1}>k-1.$
Thus,  $|M_{p,k}|=4+(k-3)=k+1$.

If $k=3$, then $M_{p,k}=\{1,2,3,4\}$ and $|M_{p,k}|=4=k+1$, by $n=\frac{q^3-1}{q-1}\ge7$.
If $k=2$ and $q\ge3$, then $M_{p,k}=\{1,2,3\}$ and  $|M_{p,k}|=3=k+1$, by $n=q+1\geq 4$. 
If $k=2$ and $q=2$, then we know $n=q+1=3$. Hence, $n-1=2$, therefore, $M_{p,k}=\{1,2\}$, i.e., $|M_{p,k}|=2$.
\end{proof}

For any statement $\mathcal E$, let
$$
{\bf 1}_{\mathcal E}=
\begin{cases}
1,&\text{if $\mathcal E$ is true};\\
0, &\text{otherwise}.
\end{cases}
$$

\begin{theorem}\label{thm:delta-count}
Assume the notation is as given above. Then we have 
\begin{equation}\label{eq:delta-count}
\delta_C(a)=k-P_C(a)-|\{g\in M_{p,k}~|~g\le n-a\}|~\text{for all}~ 1\le a\le n,
\end{equation}
and $\delta_C(0)=0$. For $2\le a\le n$,  we obtain
\begin{equation}\label{eq:delta30}
\delta_C(a-1)-\delta_C(a)
 =\mu_C(a)-{\bf 1}_{\{n+1-a\in M_{p,k}\}},
\end{equation}
and
\begin{equation}\label{eq:delta31}
\delta_C(1)=k-|M_{p,k}|
=\begin{cases}
-1,&(q,k)\ne(2,2);\\
 0,&(q,k)=(2,2).
\end{cases}
\end{equation}
\end{theorem}

\begin{proof}
By Equation \eqref{eq:delta01}, we have 
$$
\begin{aligned}
 \delta_C(a)
 =k-P_C(a)-\min\left\{
 b,\ k+1,\ \min_{\substack{u,c\ge2\\u+c\le k}}
 \max\left\{u+c,\ b+u-B_{q,u}(c)\right\}
 \right\},
\end{aligned}
$$
where $b=n-a$.
For $0\le b<n$, let
$$
M(b)=\min\left\{b,k+1,
 \min_{\substack{u,c\ge2\\u+c\le k}}
 \max\{u+c,b+u-B_{q,u}(c)\}\right\}.
$$
Then $0\leq M(b)\leq k+1$. For integer $s$ with $1\le s\le\min\{4,k+1\}$, every indexed term is at least $u+c\ge4$, sine $u,v\geq 2$. Thus,
\begin{equation}\label{eq:Mb1}
 M(b)\ge s\quad\Longleftrightarrow\quad b\ge s.
\end{equation}
For $4\le h\le k$, we have $k+1>h$. Hence,
\begin{align*}
 M(b)\le h
 &\Longleftrightarrow
 b\le h\ \text{or}~\exists ~u,c\ge2\text{ with }u+c\le h
       \text{ and } b\le h+B_{q,u}(c)-u\\
 &\Longleftrightarrow
 b\le h+\max_{\substack{u,c\ge2\\u+c\le h}}
                           (B_{q,u}(c)-u)\\
 &\Longleftrightarrow b\le g_h-1.
\end{align*}
For the second equivalence, note that the maximum exists and is at least $B_{q,2}(2)-2=1$. Hence, the case $b\le h$ is also covered.
Since $b$ and $M(b)$ are integers, we obtain 
\begin{equation}\label{eq:Mb2}
 M(b)\ge h+1\quad\Longleftrightarrow\quad b\ge g_h.
\end{equation}
Since $M(b)$ is an integer satisfying  $0\leq M(b)\leq k+1$, we have
$M(b)=|\{M(b)\ge s\}|$.
By Equation \eqref{eq:Mb1} and Equation \eqref{eq:Mb2}, we get 
$$
 M(b)=|\{g\in M_{p,k}~|~g\le b\}|.
$$
Since $b<n$, the truncation in \eqref{eq:Mqk} does not affect this equality. Therefore,  we obtain Equation \eqref{eq:delta-count}, including $a=n$, where $b=0$.

For $2\le a\le n$, let $b=n+1-a$, then  $1\le b<n$.
By Equation \eqref{eq:delta-count}, we get 
\begin{align*}
 \delta_C(a-1)-\delta_C(a)
 &=P_C(a)-P_C(a-1)
 -\bigl(|\{g\in M_{p,k}~|~g\le b\}|
              -|\{g\in M_{p,k}~|~g\le b-1\}|\bigr)\\
 &=\mu_C(a)-{\bf 1}_{\{b\in M_{p,k}\}}.
\end{align*}
Since  $P_C(1)=0$ and every element of $M_{p,k}$ is at most $n-1$,
then we get that  $\delta_C(1)=k-|M_{p,k}|$.
By Lemma \ref{lem:Mpk2}, we obtain Equation \eqref{eq:delta31}.
\end{proof}

In the following theorem, we determine the generalized symbol-pair weight hierarchies of the Hamming codes as defined in Theorem \ref{thm:Hamming}.
\begin{theorem}
Assume the notation is as given above. Suppose $k\geq 2$ and $n=\frac{q^k-1}{q-1}$. Let $C$ be the simplex code as defined in \cref{thm:simplex} and let $C^\perp$ be the dual code of $C$ with parameters $[n,n-k,3]_q$.
If $(q,k)\ne(2,2)$, then we have
\begin{equation}\label{eq:hamming-mu}
\mu_{C^\perp}(b)=
 \begin{cases}
 0,&1\le b<n,\ b\in M_{p,k},\\
 1,&1\le b<n,\ b\notin M_{p,k},\\
 2,&b=n.
 \end{cases}
\end{equation}
Therefore, 
$$
\mathcal{D}_p(C^\perp)=
\begin{cases}
\mset{4,5,\dots,n-1,n,n},  & k=2,\ q\ge 3; \\[4pt]
\mset{5,6,\dots,n-1,n,n}, & k=3; \\[4pt]
\Bigl(\{5,6,\dots,n-1\}\setminus \{g_h~|~4\le h\le k\}\Bigr) \cup \mset{n,n},  & k\ge 4.
\end{cases}
$$
For $(q,k)=(2,2)$,  then $\mathcal{D}_p(C^\perp)=\mset{3}.$
\end{theorem}

\begin{proof}
Suppose $(p,k)\neq (2,2)$. Fix $1\le b<n$ and put $a=n+1-b$. Then $2\le a\le n$.
By \cref{main} and \cref{thm:delta-count}, we have
\begin{align*}
 \mu_{C^\perp}(b)
 &=1-\mu_C(a)+\delta_C(a-1)-\delta_C(a)\nonumber\\
 &=1-\mu_C(a)+\mu_C(a)-{\bf 1}_{\{b\in M_{p,k}\}}\nonumber\\
 &=1-{\bf 1}_{\{b\in M_{p,k}\}}.
\end{align*}
If $b=n$, then we have $a=1$. Since $\delta_C(0)=0$ and $\mu_C(1)=0$, we obtain 
\begin{align*}
 \mu_{C^\perp}(n)
 &=1-\mu_C(1)+\delta_C(0)-\delta_C(1)\nonumber\\
 &=1-k+|M_{p,k}|\nonumber\\
 &=2.
\end{align*}
Suppose $k=2$ and $q\geq 3$, then we have $n=q+1$ and $M_{p,k}=\{1,2,3\}$.  Then we know
$$
\mathcal{D}_p(C^\perp)=\mset{4,5,\dots,n-1,n,n}.
$$
Suppose $k=3$, then we have = $n=\frac{q^3-1}{q-1}\geq 7$ and $M_{p,k}=\{1,2,3,4\}$.  Then we obtain
$$
\mathcal{D}_p(C^\perp)=\mset{5,6,\dots,n-1,n,n}.
$$
Suppose $k\geq 4$, then we have that  $\{1,2,3,4\}\subseteq M_{p,k}$ and  $\{g_h~|~4\le h\le k\}$ is nonempty.   Then we get
$$
\mathcal{D}_p(C^\perp)=\Bigl(\{5,6,\dots,n-1\}\setminus \{g_h~|~4\le h\le k\}\Bigr) \cup \mset{n,n}.
$$

For $(p,k)=(2,2)$, we have $n=q+1=3$, $m=n-k=1$. Hence, $\mathcal{D}_p(C^\perp)=\mset{3}.$
\end{proof}
\end{appendices}

\vskip 3mm
{\bf Acknowledgment.}
Hongwei Liu was supported by The National Natural Science Foundation of China (Grant Nos. 12271199 and 12441102). Xu Pan was supported  by  the National Natural Science Foundation of China (Grant No. 12401689), the Research Startup Fund of South-Central Minzu University (Grant No. YZY26009) and the Postdoctoral Project of Hubei Province  (Grant No. 2026HBBSHXF078).

\end{document}